\documentclass[aps,prl,reprint,superscriptaddress,nofootinbib,floatfix]{revtex4-2}
\usepackage{amsmath,amssymb,amsthm,graphicx}
\newtheoremstyle{aps}{\topsep}{\topsep}{\normalfont}{\parindent}{\itshape}{.}{ }{}
\theoremstyle{aps}
\newtheorem{theorem}{Theorem}
\usepackage[colorlinks=true,allcolors=blue]{hyperref}
\newcommand{\Ent}{\operatorname{Ent}}
\hypersetup{pdftitle={Three Coherent States Reveal a Sharp Limit on Optical Feedback},pdfauthor={Yibin Wang and Ruifeng Liu}}
\begin{document}
\title{Three Coherent States Reveal a Sharp Limit on Optical Feedback}
\author{Yibin Wang}
\email[Contact author: ]{yibinw0210@gmail.com}
\affiliation{Graduate School of Mathematics, Nagoya University, 464-8601 Nagoya, Aichi, Japan}
\author{Ruifeng Liu}
\email{ruifeng.liu@mail.xjtu.edu.cn}
\affiliation{Ministry of Education Key Laboratory for Nonequilibrium Synthesis and Modulation of Condensed Matter, Shaanxi Province Key Laboratory of Quantum Information and Quantum Optoelectronic Devices, School of Physics, Xi'an Jiaotong University, Xi'an 710049, China.}
\date{\today}
\begin{abstract}
A feedback receiver spends part of a weak pulse learning how to measure the rest. What does it gain? Let $G$ be the largest mean signal photon number in a finite coherent alphabet. At fixed mode count, optimal fixed optics with a coherent reference and photon counters comes within $O(G^{3/2})$ nats of accessible information. For three equiprobable single-mode states of equal energy with phases $120^\circ$ apart, optimal feedback closes over half this gap at $G=0.02$. As $G\to0$, that fraction vanishes even with homodyne detection, yet both receivers extract nearly all accessible information.
\end{abstract}
\maketitle

\textit{Introduction.}---Can an optical receiver learn how to measure a weak pulse from the pulse itself? A tap can reveal information about the input and guide the next measurement, but it leaves less light for that measurement. For two equally likely opposite phases, ideal continuous feedback can extract all the accessible information, the largest mutual information between input and measurement outcome~\cite{dolinar1973optimum,levitin1995optimal,fuchs1996distinguishability,holevo2025accessible,chung2017capacity}.

We allow passive optics, coherent references, photon counting and, with feedback, homodyne detection. Let $G$ be the maximum mean signal photon number per word, excluding the local reference. At fixed mode count, a receiver set before detection can come within $O(G^{3/2})$ nats of the accessible information for any finite coherent alphabet. Can feedback improve this exponent for every code?

\begin{figure*}[t]
\includegraphics[width=\textwidth]{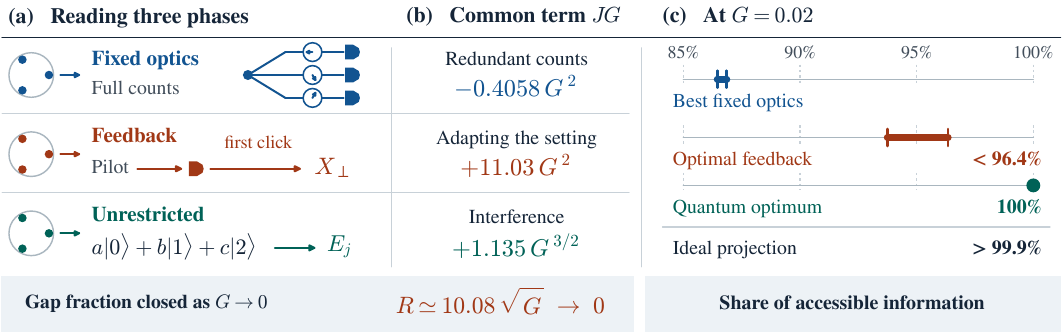}
\caption{Three equally likely phases $120^\circ$ apart in one mode. (a) The arrows in the three circles mark reference phases. A pilot selects the counting direction. The first subsequent click triggers measurement of the perpendicular quadrature $X_\perp$. A general effect $E_j$ can combine three amplitudes. (b) The three optima start at $JG$ nats as $G\to0$, with $G$ the mean signal photon number and $J\simeq1.052$. The pilot scheme in (a) attains the feedback correction. Coefficients are rounded. Feedback closes a fraction $R$ of the gap between fixed optics and the quantum optimum $I_*$. (c) Capped segments bound the optical optima relative to $I_*$ at $G=0.02$, independently of the expansions in (b). The dot marks $100\%$. The separate bound for an ideal projection includes inconclusive outcomes. AI assisted in programming the figure.}
\label{fig:main}
\end{figure*}

Three equally likely phases $120^\circ$ apart in one mode show that the $G^{3/2}$ loss can persist even with feedback. As $G$ tends to zero, the best fixed and adaptive optical receivers each extract nearly all the accessible information. Yet the fraction $R$ of the fixed receiver's shortfall recovered by feedback tends to zero [Fig.~\ref{fig:main}]. For $0<G\le1/12600$, both optima exceed $99\%$ of the total while $R<10\%$. For $1/64\le G\le1/32$, feedback closes more than half the gap.

A coherent reference already lets a counter mix amplitudes from different photon numbers. The difficulty is to exploit the two-photon amplitude while retaining the best leading information per signal photon. A receiver that quickly learns which phase to favor sacrifices some of that rate. For a phase $\phi$, the factor $\mathrm e^{2\mathrm i\phi}$ first appears with two photons in this code. In a second encoding it appears with one. The leading loss disappears although the total photon statistics and pairwise overlap magnitudes stay the same.

\textit{What a fixed interferometer can extract.}---In a weak laser link~\cite{banaszek2020quantum}, measuring several pulses together can yield more information per photon than measuring them separately~\cite{holevo1979capacity,sasaki1998superadditivity,guha2011structured}. A fixed interferometer followed by counters already makes a joint measurement. We first give a bound for arbitrary finite alphabets.

A word $\alpha=(\alpha_1,\ldots,\alpha_D)$ specifies the received amplitudes of $m$ coherent pulses with $K$ modes each, so $D=mK$. Its mean photon number is $|\alpha|^2$. For a finite code of words and their priors, write $I_*$ for the supremum of the mutual information between word and outcome over all measurements.

A fixed interferometer mixes the block with a local reference on beam splitters, phase shifters and delay lines. We allow photon-number-preserving frequency conversion (Sec.~S1.2 of the Supplemental Material~\cite{SM}\nocite{diaconis1996logarithmic,klappenecker2005mutually}) and ideal counters at all outputs. Settings may depend on the code, measurement and energy but stay fixed during detection. The reference phase must be stable relative to the signal. Uniform phase averaging erases vacuum--one-photon coherence.

\begin{theorem}\label{thm:weak}
For every code and every measurement of a block of $D=mK$ modes, there is a fixed interferometer with a coherent reference pulse of mean photon number one and ideal photon counters such that
\[
 I_{\rm meas}-I_{\rm int}\leq (12+3\ln D)G^{3/2}.
\]
Here $I_{\rm meas}$ and $I_{\rm int}$ denote the information about the word in nats obtained by the measurement and the interferometer, respectively.
\end{theorem}

The bound holds at any energy. Now scale all amplitudes of a fixed nonconstant alphabet with positive priors to zero at fixed $D$. Then $I_*=\Theta(G)$ since a displacement of order $\sqrt G$ can separate two click probabilities at order $G$ (upper bound in Sec.~S3). The fractional loss is $O(\sqrt G)$ with a code-dependent constant (Sec.~S2.2).

For two real amplitudes in one mode, Chung \textit{et al.}~\cite{chung2017capacity} obtained the same leading information for optimized displaced counting and unrestricted measurements. Kunz \textit{et al.}~\cite{kunz2020lowcost} expanded the information for finitely many energy-independent effects and showed separately how tuning a displacement can change the leading term. Theorem~\ref{thm:weak} keeps the words and priors identical in each comparison while allowing even the number of target outcomes to vary with $G$.

\textit{From probabilities to count rates.}---Why can one interferometer do this? Group outcomes as finely as desired. On the span of the coherent words, the vacuum $|0\rangle$ and the one-photon states $|1_i\rangle$, refine the effects into vectors $f_k$ with $\sum_k|f_k\rangle\langle f_k|=1$. Retain only their vacuum and one-photon components.

Omitting the common factor $\mathrm e^{-|\alpha|^2/2}$ gives the squared amplitude
\begin{equation}
 p_k=\Bigl|a_k+\sum_ic_{ki}\alpha_i\Bigr|^2
 \label{eq:pk}
\end{equation}
where $a_k=\langle f_k|0\rangle$ and $c_{ki}=\langle f_k|1_i\rangle$. Completeness makes $a,c_1,\ldots,c_D$ orthonormal columns. Complete them to an interferometer unitary~\cite{reck1994experimental}. Feed in a reference of amplitude one, the signal and vacuum at all other inputs. Then $p_k$ is the \emph{mean count} at port $k$. Indeed $\sum_k p_k=1+|\alpha|^2$. At the initial prior each port contributes the entropy of its intensity to the information rate~\cite{dolinar2011approaching}. The total rate is
\begin{equation}
 \mathcal I=\sum_k\bigl[\langle p_k\ln p_k\rangle-\langle p_k\rangle\ln\langle p_k\rangle\bigr],
 \label{eq:info}
\end{equation}
where brackets denote word averages. Write $\Ent p_k$ for the term at port $k$. We use natural logarithms and take $0\ln0=0$.

Two errors have different physical origins. Earlier counts change the prior, reducing the information in the full record relative to $\mathcal I$ by at most $O(G^2)$ at fixed $D$. Restoring the omitted photon sectors in the target measurement can change the information by $O(G^{3/2})$. The larger error allows for interference between an amplitude of order $\sqrt G$ and a two-photon amplitude of order $G$. Both bounds hold even at ports dark for some inputs (End Matter and Secs.~S2.1--S2.2).

Ports with $a_k=0$ count directly. Strong references at other ports recover the leading homodyne information. With unrestricted reference energy, balanced counting approximates any fixed homodyne readout in finite bins (Sec.~S1.2).

\textit{Why fix the number of modes?}---Hold $G>0$ fixed, however small, and increase $D$. There are codes for which every fixed interferometer with coherent references and photon counters yields at most $72G$ nats. Yet, conditional on finding exactly two photons, a joint measurement identifies the word with probability at least $15/16$. This rare event alone reveals nothing. Given the event, the decoded label carries information of order $\ln D$ (Sec.~S2.3). Thus a bound uniform over codes needs the logarithmic dependence on dimension in Theorem~\ref{thm:weak}.

\textit{Can feedback improve the exponent?}---Take one mode of amplitude $\sqrt G\,\varepsilon$, with $\varepsilon$ uniform on $1,w,w^2$ and $w=\exp(2\pi\mathrm i/3)$. Numerical bounds at selected energies show a gap in minimum decision error for coherent references, counting and feedback~\cite{nakahira2018optimal}. Two records can favor the same guess with different confidence.

Izumi \textit{et al.}~\cite{izumi2012displacement} compared the mutual information of decisions from displacement receivers with and without feedback. Fujiwara \textit{et al.}~\cite{fujiwara2013performance} numerically optimized the prior for a three-step receiver with dark counts. We fix the prior and optimize the information in the full record over each receiver class.

Let $I_{\rm fb}$ be the supremum for passive optics with coherent references and photon counting or homodyne detection. Earlier observations can determine the settings and how much of the remaining signal to use. The signal budget holds on every record. We allow arbitrarily many rounds and limits whose probabilities for every finite grouping of outcomes can be approximated simultaneously for all inputs by finite protocols (Sec.~S1.2). Fixed interferometers with coherent references and counters form a subclass with supremum $I_{\rm fix}$.

Let $J=\max_\beta\Ent|\beta+\varepsilon|^2$ be the best intensity entropy of a single counting port [Eq.~\eqref{eq:info}]. Here $\beta$ is the ratio of reference to signal amplitude at that port, with the input phase factored out of the signal. One maximizing ratio is $-r_*$, $3<r_*<4$. Write $C_3=\sqrt2\,Jr_*/(1+r_*)$.

\begin{theorem}\label{thm:gap}
For these three phases the optima obey
\begin{equation}
 \begin{aligned}
 I_{\rm fix}&=JG+K_{\rm fix}G^2+O(G^3),\\
 I_{\rm fb}&=JG+K_{\rm fb}G^2+O(G^{5/2}),\\
 I_*&=JG+C_3G^{3/2}+O(G^2)
 \end{aligned}
 \label{eq:orders3}
\end{equation}
as $G\downarrow0$, with $K_{\rm fix}<0<K_{\rm fb}$ (End Matter). Both $I_{\rm fix}/I_*$ and $I_{\rm fb}/I_*$ tend to one. The fraction of the gap closed by feedback is
\begin{equation}
 R(G)=\frac{I_{\rm fb}-I_{\rm fix}}{I_*-I_{\rm fix}}
 =\frac{K_{\rm fb}-K_{\rm fix}}{C_3}\sqrt G+O(G).
 \label{eq:fraction}
\end{equation}
For $0<G\le1/16$,
\begin{equation}
 \tfrac3{20}G^{3/2}<I_*-I_{\rm fb}\le12G^{3/2}.
 \label{eq:range}
\end{equation}
\end{theorem}

The exponent in Theorem~\ref{thm:weak} is therefore sharp. For any finite code, denote the best fixed value by $I_{\rm fix}$. Taking the supremum over target measurements bounds $I_*-I_{\rm fix}$ by $(12+3\ln D)G^{3/2}$. For these three signals even $I_*-I_{\rm fb}$ has leading term $C_3G^{3/2}$ with $C_3>0$. Thus no $o(G^{3/2})$ guarantee can hold for all codes, even at $D=1$ with feedback.

Feedback adds $K_{\rm fb}G^2$ to $JG$ at second order. The gain over fixed optics also includes the avoided counting loss, so its coefficient is $K_{\rm fb}-K_{\rm fix}\simeq11.44$. Section~S4.8 collects finite-energy bounds on $R$.

\textit{Where the phase enters.}---The cross term bounded in Theorem~\ref{thm:weak} now determines the leading loss. How can two photons matter at order $G^{3/2}$ when their probability is only of order $G^2$? The first three amplitudes of the signal are proportional to $1,\sqrt G\,\varepsilon,G\varepsilon^2/\sqrt2$. An unrestricted measurement can weight them separately. In each of three informative outcomes, choose the vacuum component of the measurement vector of order $\sqrt G$. The vacuum and one-photon terms then both have order $\sqrt G$. Their cross term with the two-photon amplitude has order $G^{3/2}$ and can enhance the contrast between outcomes. Grouping photon numbers modulo three bounds this contribution for every measurement (End Matter).

\textit{Redundant counts.}---For sufficiently small positive $G$, a globally optimal fixed network has three outputs of amplitudes
\begin{equation}
 \sqrt{G/3}\,(\varepsilon-r_G w^j),\quad
 j=0,1,2,\quad r_G=r_*+O(G).
 \label{eq:design}
\end{equation}
The receiver keeps every count. At fixed input phase, the port labels of two detected photons are independent. Averaging over that phase correlates them, so the second label conveys less new information. Among settings of maximal initial rate, three equal weights minimize this redundancy. Symmetry alone leaves open whether trading some initial rate for less redundancy could help. Section~S4.4 rules out an improvement over Eq.~\eqref{eq:design} even with energy-dependent settings, unequal splitting, a growing number of ports or arbitrarily bright references. Keeping $r_*$ fixed already gives the exact second-order coefficient.

\textit{The cost of learning a setting.}---At a ratio near $-r_*$ or its rotations, a click can change the best measurement on the remaining $O(G)$ light. But a click occurs with probability $O(G)$, while silence changes the phase probabilities by only $O(G)$. Either way the expected gain is $O(G^2)$.

Could a brighter reference reveal sooner which phase to favor? Call a click ordinary if the reference ratio has modulus at most four. Through the first round with an ordinary click (or to the end if none occurs), let $B$ be the mean signal energy spent at larger ratios or on homodyne detection. At each such tap of signal energy $g$, the change in the posterior mean of $\varepsilon$ has zero mean given the past. Its conditional mean square is at most four times the conditional mutual information, hence $O(g)$ uniformly in reference strength. The variances of these increments add, so their sum has root mean square $O(\sqrt B)$. This bias can raise the rate, but each path has at most $G$ signal energy left. The return beyond $O(G^2)$ is at most $O(G\sqrt B)$.

Even an arbitrarily bright reference cannot replenish the signal. Gaining order $G^{3/2}$ this way requires bias of at least order $\sqrt G$, costing a nonvanishing fraction of the signal. At the uniform prior these taps fall short of $J$ by at least a fixed $\delta>0$ per signal photon. The resulting cost of at least $\delta B$ would be of order $G$, spoiling the leading term. For protocols yielding $I\ge JG-CG^2$ with fixed $C>0$, balancing this cost against the return forces $B=O(G^2)$ (Sec.~S4.2).

An asymptotically optimal receiver uses a pilot of mean signal energy $O(G^2)$ to select one of three reference phases. It counts along that direction until the first click, then measures the perpendicular quadrature to distinguish the other two phases. The pilot supplies about $67\%$ of the net gain coefficient $K_{\rm fb}-K_{\rm fix}$. Its reference cost can grow as $G^{-2}$ (End Matter). No fixed number of rounds attains $K_{\rm fb}$. All settings in a round must be chosen before any detector in it reports. Adding detectors to that round cannot let an early click redirect any of the light already assigned to it.

\textit{A change of encoding.}---Does the loss follow from how well separated the three signals are? For uniform $k=0,1,2$, compare the words
\[
 \sqrt G(w^k,0),\qquad \sqrt{G/2}(w^k,w^{2k}),\quad k=0,1,2 .
\]
The extra mode in the first code is vacuum. In both codes the total photon number is Poisson with mean $G$. Distinct words in either code have overlap modulus $\mathrm e^{-3G/2}$, although overlap phases can differ. In the first code the factor $w^{2k}$ appears only from two photons onward. In the second, both phase factors are present at one photon. A fixed Fourier interferometer then comes within $O(G^2)$ nats of that code's own quantum optimum. The leading rates are $J$ and $3\ln2$ nats per signal photon, respectively. Total photon statistics and overlap magnitudes together are insufficient to predict the order of the loss. Section~S6 treats the full Fourier family using the known quantum optimum~\cite{kaszlikowski2004criteria,englert2010well,holevo2025accessible}.

\textit{From the limit to a finite pulse.}---At $G=0.02$ the leading term in Eq.~\eqref{eq:fraction} already exceeds one. Even the asymptotically optimal pilot would overspend the signal on some records. We instead bound the three optima at the actual energy.

For $0<f<1$, the condition $R<f$ is equivalent to $I_{\rm fb}<(1-f)I_{\rm fix}+fI_*$. Thus specific fixed and quantum measurements suffice on the right. On the left we charge for the light spent acquiring a bias, then bound the return on the remaining signal (End Matter).

To bound $R$ from below we reverse the comparison, using upper bounds on $I_{\rm fix}$ and $I_*$ and an explicit feedback strategy. A different pilot uses clicks that exchange two posterior probabilities. Two such comparisons select a favored phase. Counting until the first click and switching to the perpendicular quadrature then give the required gain. This strategy uses a limit of finite protocols with no common bound on reference energy. We find
\begin{equation}
 \tfrac12<R(G)<\tfrac34\quad (1/64\le G\le1/32).
 \label{eq:point}
\end{equation}
This includes the calibration interval below.

\textit{Two simpler measurements.}---At $G=0.02$, two counting steps beat every fixed network. A separate four-outcome projection beats the entire feedback class.

Split the pulse equally. On each half record zero, one or at least two counts. One bit controls the second counter. Keep the reference phase after silence and rotate it by $120^\circ$ otherwise. The nine records retained for inference yield over $1\%$ more information than the fixed bound $GJ$ (Secs.~S4 and S5.1). Equation~\eqref{eq:point} concerns optimal feedback.

To exceed optical feedback, project onto
\begin{equation}
 |f_j\rangle=\frac{-|0\rangle+w^j|1\rangle+w^{2j}|2\rangle}{\sqrt3},
 \quad j=0,1,2 ,
 \label{eq:projection}
\end{equation}
and their orthogonal complement. The fixed vacuum amplitude $-1/\sqrt3$ gives $I_{\rm proj}/G\to1<J$ as $G$ vanishes. The construction attaining $C_3$ scales that amplitude as $\sqrt G$.

For input $w^k$, the one- and two-photon amplitudes add and oppose the vacuum amplitude at $j=k$. The match has probability $\mathrm e^{-G}(1-\sqrt G-G/\sqrt2)^2/3$. A match is the least likely conclusive outcome at this energy. The inconclusive probability is below $2\times10^{-6}$. Including that outcome, the ideal projection beats the feedback bound by over $3\%$ here and by over $1\%$ for $0.01\le G\le1/16$.

Section~S4.5 gives $I_*$ exactly for $0<G\le1/50$. Despite its lower limiting rate, the projection nearly attains $I_*$ at $G=0.02$. Sections~S4.9 and S5.1 give [Fig.~\ref{fig:main}(c)]
\[
 \frac{I_{\rm fb}}{I_*}<96.4\%,\qquad
 \frac{I_{\rm proj}}{I_*}>99.9\%.
\]

\textit{Testing the advantage.}---A proposed experiment uses matches and inconclusive results to test for a gain above $1\%$ over $I_{\rm fb}$ at the true energy. It does not measure $R$. The test uses $32$ million independent trials of one channel. Inputs are drawn independently and uniformly, and the receiver learns about each input only from the pulse. If independent calibration establishes $|G-0.02|\le10^{-4}$ for the common signal energy, the probability of false rejection under the null and the miss probability for the ideal projection are each below $3\%$. These bounds exclude calibration failures. Sections~S5.2 and S5.3 give the preassigned test, its assumptions and separate bounds on loss, phase error and failures. Implementing the projection with sufficient accuracy remains open.

\textit{Discussion.}---A fixed interferometer can use the vacuum and one-photon components of a refined measurement to set the fields at its output ports. This accounts for the leading information of a fixed finite alphabet. The next contribution depends on which photon sectors carry the phase. For three phases in one mode, a general measurement can use the two-photon amplitude while retaining the best leading rate. Feedback must learn how to measure the remaining light from the same weak pulse. It improves the second-order term but leaves the leading shortfall intact.

The two encodings suggest a different way to reduce that shortfall. Putting both phase factors in the one-photon sector makes them available to a fixed interferometer already at leading order. This changes the precision of optical readout even at identical total photon statistics and pairwise overlap magnitudes.

\textit{Data availability.}---%
This work is theoretical. Sections~S4 and S5 of the Supplemental Material~\cite{SM} give the expansions and bounds used to obtain the information fractions in Fig.~\ref{fig:main}. No experimental data were collected.

\textit{Conflicts of interest.}---%
The authors declare no conflicts of interest.

\section*{AI Use Disclosure}
OpenAI Codex (GPT-6) assisted with the mathematical derivations, the programs for numerical checks and figures, the literature search, and the manuscript revision. We directed the analysis and used symbolic calculations, numerical tests, and independent AI reviews to check the results.

\bibliography{Reference,sm}
\clearpage
\section*{End Matter}

\textit{Information.}---For a nonnegative random variable $Y$ define $\Ent Y=\langle Y\ln Y\rangle-\langle Y\rangle\ln\langle Y\rangle$. For $p\geq0$ and $q>0$ let $\mathsf d(p,q)=p\ln(p/q)-p+q$. Then
\begin{equation}
 \langle\mathsf d(Y,q)\rangle=\Ent Y+\mathsf d(\langle Y\rangle,q).
 \label{eq:ent}
\end{equation}
For outcome probabilities $P_k$ depending on the word, the mutual information is $\sum_k\Ent P_k$.

\textit{Proof of Theorem~\ref{thm:weak} (main steps).}---Let $g=|\alpha|^2$, $A=\langle g\rangle>0$, $x=DG/A$ and $\mathcal I=\sum_k\Ent p_k$. We show that the loss is at most $(12+3\ln x)A\sqrt G$, which increases with $A$ up to $G$. The single-block bound in Sec.~S3 gives $I_*\leq A(2+\ln x)$, so we need only consider $\sqrt G<(2+\ln x)/(12+3\ln x)$.

Write $p_k=|\mathcal A_k|^2$ as in Eq.~\eqref{eq:pk}. The exact probabilities are $P_k=\mathrm e^{-g}|\mathcal A_k+r_k|^2$, where the amplitudes from two or more photons satisfy $\sum_k|r_k|^2=\mathrm e^g-1-g$. To compare $\sum_k\Ent P_k$ with $\mathcal I$, we expand $\mathsf d(|\mathcal A_k+r_k|^2,Q_k)$ in $r_k$. We choose $Q_k$ slightly larger than $\langle p_k\rangle$, distributing the extra weight over the photon sectors to control the logarithm at dark outputs (Sec.~S2.1). The linear term summed and averaged is bounded in magnitude by
\begin{equation}
 2\sqrt{\langle\mathrm e^g-1-g\rangle}\,
 \Bigl[\sum_k\langle p_k\ln^2(p_k/Q_k)\rangle\Bigr]^{1/2}.
 \label{eq:step1}
\end{equation}
The first square root is of order at most $\sqrt{GA}$. Why does the second grow only logarithmically with the number of modes? Write $z_k=\mathcal A_k-\langle\mathcal A_k\rangle$ and $V_k=\langle|z_k|^2\rangle$. We have $p_k/Q_k\leq1+|z_k|^2/V_k$ when $V_k>0$. The total weight $\sum_k V_k$ is at most $A$. For $s>0$, the part of this weight where $|z_k|^2>sV_k$ is small because $|z_k|^2\leq4G|c_k|^2$ and $\sum_k|c_k|^2=D$. In fact,
\begin{equation}
 \sum_k\langle|z_k|^2\,{\bf1}_{|z_k|^2>sV_k}\rangle
 \leq A\min(1,4x/s).
\end{equation}
Integrating this tail and using $y|\ln y|\leq|1-y|(1+\max\{0,\ln y\})$ for $y=\sqrt{p_k/Q_k}$ bounds the second square root by a constant times $\sqrt A(1+\ln x)$.

For the counters, observe independent Poisson processes of rates $p_k$ over a unit interval. Given the counts, the arrival times reveal nothing further. Let $\pi_s$ be the posterior word distribution at time $s$. The rate of information is $\mathbb E\sum_k\Ent_{\pi_s}p_k$. A click at output $l$ reweights the words in proportion to $p_l$, so the conditional mean $q_k$ of $p_k$ changes to $\langle p_kp_l\rangle_{\pi_s}/q_l$. Accounting also for intervals without clicks, the rate decreases at the mean value of
\begin{equation}
 \mathcal L(\pi_s)=\sum_{k,l}\mathsf d(\langle p_kp_l\rangle_{\pi_s},q_kq_l),
\end{equation}
omitting dark outputs. Thus the information in the counts falls short of $\mathcal I$ by $\int_0^1(1-s)\mathbb E\mathcal L(\pi_s)\,\mathrm ds$. In Sec.~S2.1 we bound this integral by $(20+\ln x)GA$. Combining it with Eq.~\eqref{eq:step1}, the quadratic remainder and the normalization terms gives the stated coefficient.

\textit{Proof of Theorem~\ref{thm:gap} (main steps).}---Put $\Phi(\beta,z)=\Ent|\beta+\varepsilon+z\varepsilon^2|^2$, $r=r_*$, $\mu=1+r^2$, $x=r/\mu$ and $h(v)=(1-v)\ln(1-v)+v$. Summing over the signal column gives $\mathcal I\le GJ$. At radius $r$ in Eq.~\eqref{eq:design}, the total count is Poisson with mean $\mu G$, independent of the input. For a pair, the likelihood relative to two independent uniform labels is $1+2x^2$ for equal ports and $1-x^2$ otherwise. Their mutual information times $-\mu^2/2$ gives
\begin{equation}
 K_{\rm fix}=-\tfrac16\mu^2[h(-2x^2)+2h(x^2)] .
 \label{eq:fixedcoef}
\end{equation}
Far from the three maxima, the loss of initial rate dominates any savings in redundancy. Near them the loss is quadratic. Varying the signal weights in the Poisson identity above then bounds both the spread of settings and the weight imbalance (Sec.~S4.4).

\textit{The quantum correction.}---For general measurements, replace $-1$ in Eq.~\eqref{eq:projection} by $-r_*\sqrt G$. For $r_*^2G\leq1$ the three resulting vectors give rank-one effects completed by the remaining vacuum weight and the higher photon sectors. This measurement yields
\begin{equation}
 G\mathrm e^{-G}\Phi(-r_*,\sqrt{G/2}).
\end{equation}
With $Y=|-r_*+\varepsilon|^2$ and $\kappa=\ln\langle Y\rangle-\langle\ln Y\rangle$, stationarity gives $\langle\varepsilon\ln Y\rangle=-r_*\kappa$. Since $\varepsilon^2=\varepsilon^*$, the maximum directional derivative of $\Phi$ in $z$ at $(-r_*,0)$ occurs along positive real $z$ and equals
\begin{equation}
 2(r_*^2-r_*)\kappa=\sqrt2\,C_3 ,
\end{equation}
where $J=(r_*^2-1)\kappa$. This gives $I_*\geq GJ+C_3G^{3/2}-O(G^2)$.

To bound a measurement that can change with $G$, we need a single constant $\Lambda$ such that
\begin{equation}
 \Phi(\beta,z)\leq J+\sqrt2\,C_3|z|+\Lambda|z|^2 .
 \label{eq:envelope}
\end{equation}
At $z=0$ the only maxima occur at $\beta=-r_*w^j$. The loss from the nearest maximum is at least quadratic locally (Sec.~S4). All three intensities there are positive. A shift of distance $d$ can therefore increase the linear term by at most $O(d|z|)$ at a cost of at least $c d^2$ with $c>0$. Away from these maxima there is a strict gap for small $|z|$, even as $|\beta|\to\infty$, where the joint limit with $z\to0$ is 1. For larger $|z|$, the variance of the intensity divided by its mean bounds $\Phi$ by $6(1+|z|^2)$.

Group photon numbers modulo three, writing the state as $\sum_{k=0}^2\varepsilon^k|\psi_k\rangle$, with $p_k=\|\psi_k\|^2$. A refined outcome has amplitude $a_i+b_i\varepsilon+c_i\varepsilon^2$. For $b_i\ne0$ apply Eq.~\eqref{eq:envelope} with $\beta=a_i/b_i$ and $z=c_i/b_i$. For $b_i=0$ its intensity entropy is at most $J|c_i|^2$. Since $\sum_i|b_i|^2=p_1$ and $\sum_i|c_i|^2=p_2$, summing and using Cauchy--Schwarz gives, for $\Lambda\geq J$,
\begin{equation}
 I_*\leq Jp_1+\sqrt2\,C_3\sqrt{p_1p_2}+\Lambda p_2 .
\end{equation}
Now $p_1=G+O(G^2)$ and $p_2=G^2/2+O(G^3)$ give the desired upper expansion.

\textit{Information in a tap.}---With posterior $p$ put $b=|\langle\varepsilon\rangle_p|$. Each tap gives at most $\Ent_p|\beta+\varepsilon|^2$ nats per signal photon, taking the large-reference limit for homodyne. For $Y=|\beta+\varepsilon|^2$, expand $h(1-Y/(1+|\beta|^2))$ in harmonics of the input phase. Harmonics of order divisible by three are constant across inputs. The other complex harmonics have means of modulus $b$. Bounding the sum, then pairing the first harmonic with the separate mean-intensity term, gives two bounds (Sec.~S4.3)
\begin{equation}
 \min\{J+7b/5,\ 16/15+b\}.
 \label{eq:tap}
\end{equation}

\textit{The feedback coefficient.}---With the same $r,\mu,x,h$,
\begin{equation}
 \begin{aligned}
 c&=\tfrac23\mu[h(2x)-h(-x)],\\
 K_{\rm fb}&=\underbrace{\tfrac{cr+\mu(1+x-J)}2}_{K_0}
 +\underbrace{\tfrac{c^2}{4(J-1)}}_{K_{\rm p}} .
 \end{aligned}
 \label{eq:optimal}
\end{equation}
Write $m$ for the complex posterior mean of the phase. With reference ratio $-rz$, $z$ one of the phases, the rate at small bias is $J+c\operatorname{Re}(\bar z m)+O(|m|^2)$. A tap of signal energy $g$ shifts the mean by $rzg$ to leading order if no photon arrives. A click has probability $\mu g$ to this order and leaves mean $-xz$ in the limit. The best new rate is $1+x$, attained by measuring the quadrature perpendicular to $z$ (Sec.~S4.2). The gains integrate to $crG^2/2$ and $\mu(1+x-J)G^2/2$.

A large reference can build bias more quickly. Its initial rate tends to one, so it sacrifices $J-1$ per signal photon. For near-optimal receivers, Sec.~S4.2 bounds the mean energy spent on such taps before a moderate-reference click by $O(G^2)$. If their accumulated posterior increments have root mean square $vG$, the energy cost is at least $v^2G^2$ to leading order. These increments have zero conditional mean. Conditioning their final sum on each earlier history shows that even adaptive phase selection adds at most $cvG^2$ to this order. Maximizing $cv-(J-1)v^2$ gives $K_{\rm p}$.

Two successive binary probes, each using a sequence of counts, can prepare the three posterior means $vGz$ to leading order at this cost. The first selects $vG$ or $-vG/2$ on the real axis. In the latter case the second adds $\pm\mathrm i\sqrt3\,vG/2$. Counting along the selected direction then realizes the linear gain. Section~S4.2 constructs the probes, accounts for splitter losses and controls the remainder uniformly in the upper bound. With at most $n$ rounds, the coefficient is at most $K_{\rm p}+(1-1/n)K_0$ because a round cannot use its own outcomes to set its optics.

For counting alone with uniformly bounded reference ratios the coefficient is at most $K_0$. The pilot uses ratios of order $1/G$. Its two binary probes use a total of $(\ln3)/G^2$ incident reference photons on average along the all-zero branch of the construction in Sec.~S4.2.

\textit{Finite energy.}---Stop just before the next tap would take the total signal energy spent above $s$. Write $b_s$ for the resulting posterior bias. The stopped record can itself be generated by measuring a pulse of energy $s$. Coherent-state overlaps factor at each tap. Summing the Gram matrices of the outcome amplitudes times the remaining overlaps restores the preceding overlaps, even for branches of different lengths. For the photon sectors modulo three at energy $s$, positivity and Cauchy--Schwarz bound the mean bias by
\begin{equation}
 \mathbb E b_s\leq\sum_{k=0}^2\sqrt{p_k(s)p_{k+1}(s)}
 \leq\sqrt s+\frac{s+s^{3/2}}{\sqrt2},
\end{equation}
with cyclic indices. For each tap its preceding bias persists over an interval in $s$ equal to its energy. Integrating the bounds in Eq.~\eqref{eq:tap} gives
\begin{equation}
 \begin{aligned}
 I_{\rm fb}/G&\leq\min\{J+7f/5,16/15+f\},\\
 f&=2\sqrt G/3+G/(2\sqrt2)+2G^{3/2}/(5\sqrt2).
 \end{aligned}
\end{equation}

At $G=0.02$, Sec.~S5.1 evaluates the nine counting records and the four projection outcomes. Comparing with the fixed bound $GJ$ and the second feedback bound above gives
\[
 I_2>1.01\,GJ,\qquad I_{\rm proj}>1.03\,G(16/15+f).
\]

\textit{Bounds on the fraction.}---Write $L,U,Q$ for $I_{\rm fix},I_{\rm fb},I_*$ divided by $G$. Through $G=1/16$,
\[
 J-0.48G<L<J-G/4,\quad U>J+2G .
\]
The first inequality uses the three ports at $r_*$. For the second, reveal the fixed counts gradually. A weighted sum of early counts predicts part of the later record. Its covariance with the input bounds the redundancy from below for every network. Switching at the first click gives the bound on $U$, adding the pilot for $G\ge1/64$. A diagonal bound in the photon residue basis gives $Q<J+1.2\sqrt G$ and, when optimized, the exact $Q$ through $G=1/50$ (Sec.~S4.5). Together these estimates give $R>7\sqrt G/4$ (Sec.~S4.8).

Charging the signal spent to build a bias gives $R<11.22\sqrt G$. For $G\le10^{-4}$ one also has $1-L/Q<1.1\sqrt G$, giving the simultaneous guarantee (Secs.~S4.6--S4.8). On the interval in Eq.~\eqref{eq:point}, the pilot and the first-click time yield a quartic lower bound on $I_{\rm fb}$ above $(I_{\rm fix}+I_*)/2$. Applying the bias cost bound to the initial part of the pulse and integrating a sharper rate bound over the rest gives $I_{\rm fb}<(I_{\rm fix}+3I_*)/4$ (Sec.~S4.9).

\end{document}

\setcounter{page}{8}
\title{Supplemental Material for\texorpdfstring{\\}{} Three Coherent States Reveal a Sharp Limit on Optical Feedback}
\author{Yibin Wang}
\email[Contact author: ]{yibinw0210@gmail.com}
\affiliation{Graduate School of Mathematics, Nagoya University, 464-8601 Nagoya, Aichi, Japan}
\author{Ruifeng Liu}
\email{ruifeng.liu@mail.xjtu.edu.cn}
\affiliation{Ministry of Education Key Laboratory for Nonequilibrium Synthesis and Modulation of Condensed Matter, Shaanxi Province Key Laboratory of Quantum Information and Quantum Optoelectronic Devices, School of Physics, Xi'an Jiaotong University, Xi'an 710049, China.}
\date{\today}
\maketitle

Sections~\ref{sec:weak} and \ref{sec:light} prove Theorem~1. Sections~\ref{sec:correction}--\ref{sec:qopt} derive the corrections in Theorem~2 and identify fixed and quantum optima. See Sec.~\ref{sec:ratio} for a table of finite-energy bounds, Sec.~\ref{sec:orthogonal} for two receivers and two tests, and Sec.~\ref{sec:finite} for the encoding comparison. OpenAI Codex (GPT-6) assisted with derivations and numerical checks.

\section{Signals, receivers, and information}\label{sec:basics}

\subsection{Signals and mutual information}\label{sec:signals}
The received coherent word $\ket\alpha$, $\alpha\in\mathbb C^{\sD}$, has mean signal photon number $|\alpha|^2$ in $\sD$ modes. Brackets denote averages over the support of a finite prior. Set $A=\langle|\alpha|^2\rangle$ and take $G\geq\max_\alpha|\alpha|^2$. We count the phase-coherent local reference separately. We use nats, write $D$ for relative entropy and set $0\ln0=0$.

For $p\ge0$ and $q>0$, $\mathsf d(p,q)=p\ln(p/q)-p+q$ is nonnegative and jointly convex. For $Y\ge0$ of finite mean,
\begin{equation}
 \langle\mathsf d(Y,q)\rangle=\Ent Y+\mathsf d(\langle Y\rangle,q),\qquad
 \Ent Y=\langle Y\ln Y\rangle-\langle Y\rangle\ln\langle Y\rangle.
 \label{eq:ent}
\end{equation}
For outcome probabilities $P_k$ depending on the word, $I=\sum_k\Ent P_k$. Grouping general outcomes by posterior into cells of small diameter loses arbitrarily little information. Cell posteriors are averages and entropy is uniformly continuous on the finite simplex. Rank-one refinement on a finite signal span can only increase information.

\subsection{Optical records}\label{sec:optical}
A fixed receiver sets its interferometer and reference in advance. Feedback may adjust beam splitters, phase shifters, delay lines, switches, absorbers and coherent references after each observation. We allow photon-number-preserving frequency conversion and exclude amplifiers and squeezers. Counter $j$ reports a Poisson count of mean $|\gamma_j+(u_j,\alpha)|^2$, with $(u,\alpha)=\sum_i u_i\alpha_i$ and $\gamma_j,u_j$ determined by the past. Each record fixes a passive network, so
\begin{equation}
 \sum_j|(u_j,\xi)|^2\le|\xi|^2\quad\text{for all }\xi\in\mathbb C^{\sD}\text{ on each record}.
 \label{eq:passive}
\end{equation}
This also holds with homodyne outputs and conditional on independent random settings.

We admit limits if finite protocols with processing approximate each finite grouping simultaneously for all words. Bounds pass by continuity. For a generating sequence of finite-valued reports, it suffices to approximate every finite prefix. Events approximable by prefix events in mixture probability form a sigma field by truncation of countable unions. Approximate all cells at one prefix, resolving overlaps and omissions arbitrarily. The total error bounds misclassification, so errors vanish for each positive-prior word. For right-continuous counts or continuous quadrature traces on a finite interval, rational thresholds at rational times and the endpoint generate the coordinate sigma field.

Given the past, compare a Poisson count of intensity $\lambda$ with a Poisson law of mean $\langle\lambda\rangle$ at the current prior. By Eq.~\eqref{eq:ent} the average log likelihood ratio $\Ent\lambda$ equals the conditional information plus the divergence of the marginal from that law. A dark port contributes zero. Product comparison gives the sum bound for fixed optics.

After removing a known offset, homodyne detection of $\xi=(u_j,\alpha)$ gives a Gaussian of mean $X=\Rea(\mathrm e^{-\mathrm i\theta}\xi)$ and variance $1/4$. Centering the comparison Gaussian at $\langle X\rangle$ bounds information by $2\Var X$, also the limit of $\Ent|\gamma\mathrm e^{\mathrm i\theta}+\xi|^2$ by expansion about the mean intensity as real $\gamma\to\infty$.

Given the word, balanced mixing with $L\mathrm e^{\mathrm i\theta}$ gives independent Poisson counts $N_\pm$ of means $|\xi\pm L\mathrm e^{\mathrm i\theta}|^2/2$. For $v=t/(2L)$ the characteristic function of $(N_+-N_-)/(2L)$ is $\exp[(L^2+|\xi|^2)(\cos v-1)+2\mathrm i LX\sin v]\to\exp(\mathrm i tX-t^2/8)$ as $L\to\infty$. Interval probabilities converge for each word, as do products on finite grids. These grids suffice by the prefix argument above. Thus fixed homodyne detection leaves $I_{\rm fix}$ unchanged with unrestricted reference energy.

\section{Converting a measurement into an interferometer}\label{sec:weak}

\subsection{The conversion bound}\label{sec:conversion}
We compare both receivers with the same sum $\mathcal I$ of intensity entropies. At fixed mode count, higher photon amplitudes change the refined information by $O(G^{3/2})$, even at dark ports. Earlier counts change the prior, costing the interferometer only $O(G^2)$. We keep both the mean energy $A$ and the peak $G$ in the bounds.

\begin{theorem}[weak blocks]\label{thm:weak}
In the setting of Sec.~\ref{sec:basics} assume $A>0$ and put $x=\sD G/A$. Given any measurement extracting $I_{\rm meas}$ nats, a fixed interferometer with a coherent reference of mean photon number one and photon counters extracts $I_{\rm int}$ nats with
\begin{equation}
 I_{\rm meas}-I_{\rm int}\leq (12+3\ln x)A\sqrt G\leq(12+3\ln\sD)G^{3/2}.
 \label{eq:explicit}
\end{equation}
\end{theorem}

\begin{proof}
Increase $A$ to $G$ for the second inequality. Constant words, including $A=0$, give zero loss. Put $t=\sqrt G$, $z=\ln x$. Lemma~\ref{thm:light} gives $I_{\rm meas}\le A(2+z)$, so we need only consider
\begin{equation}
 0<t<u=\frac{2+z}{12+3z}<\frac13 .
 \label{eq:small-t}
\end{equation}

\textit{From probabilities to intensities.} Group outcomes finely using the strict margin below. On the span of the words, vacuum and one-photon states $\ket{1_i}$, refine as in Sec.~\ref{sec:signals}. The effects $\ket{f_k}\bra{f_k}$ sum to the span projection, so $a_k=\langle f_k|0\rangle$, $c_{ki}=\langle f_k|1_i\rangle$ satisfy
\begin{equation}
 \sum_k |a_k\xi_0+(c_k,\xi)|^2=|\xi_0|^2+|\xi|^2,\qquad\sum_k|c_k|^2=\sD .
 \label{eq:frame}
\end{equation}
Complete the columns to a unitary~\cite{reck1994experimental}. Inputs $1,\alpha$ and vacuum give independent Poisson counts of means $p_k=|\mathcal A_k|^2$, $\mathcal A_k=a_k+(c_k,\alpha)$. Put $\mathcal I=\sum_k\Ent p_k$ and let $I$ be the refined information.

\textit{Amplitude fluctuations.} Put $\beta=\alpha-\langle\alpha\rangle$, $z_k=(c_k,\beta)$, $V_k=\langle|z_k|^2\rangle$ and $|\langle\alpha\rangle|=\nu\sqrt A$ with $\nu<1$. By Eq.~\eqref{eq:frame},
\begin{equation}
\begin{aligned}
 \mathcal A_k&=\Ab_k+z_k,\quad \Ab_k=\langle\mathcal A_k\rangle,
 &\langle p_k\rangle&=|\Ab_k|^2+V_k ,\\
 W&=\sum_k V_k=\langle|\beta|^2\rangle=(1-\nu^2)A,
 & B&=\max|\beta|\leq(1+\nu)\sqrt G .
\end{aligned}
\label{eq:means}
\end{equation}
For every nondecreasing function $F\geq0$, and a random variable $E$ with $\Pr(E>t)=\mathrm e^{-t}$ for $t\geq0$,
\begin{equation}
 \sum_k\Bigl\langle|z_k|^2F\Bigl(\frac{|z_k|^2}{V_k}\Bigr)\Bigr\rangle\leq W\,\bigl\langle F(s_0\mathrm e^{E})\bigr\rangle_E,\qquad s_0=\frac{\sD B^2}W .
 \label{eq:tail}
\end{equation}
Ignore $V_k=0$. Since $|z_k|^2\le|c_k|^2B^2$, the event $|z_k|^2>sV_k$ requires $V_k<|c_k|^2B^2/s$. Summing $V_k$ over these ports bounds its weight by $W\min(1,s_0/s)=W\Pr(s_0\mathrm e^E>s)$.

\textit{The joint measurement.} Put $g=|\alpha|^2$, $\tau_g=\mathrm e^g-1-g\leq g^2/[2(1-g/3)]$. The amplitudes are $\langle f_k|\alpha\rangle=\mathrm e^{-g/2}(\mathcal A_k+r_k)$ with $\sum_k|r_k|^2=\tau_g$. To control logarithms at dark outputs, use the $j$-photon projections $\id_j$ to increase the means. Set
\begin{equation}
\begin{aligned}
 Q_k&=\langle p_k\rangle+\omega_k,&\omega_k&=\frac{GA}{2\sD}|c_k|^2+\tilde\omega_k,&\tilde\omega_k&=\langle f_k|\Omega|f_k\rangle,\\
 \Omega&=\frac AG\sum_{j\geq2}\frac{G^j}{j!}\frac{\id_j}{\Tr\id_j},&\sum_k\omega_k&\leq\kappa=\frac{GA}2+\frac AG\,\tau_G .
\end{aligned}
\end{equation}
For $P_k=\mathrm e^{-g}|\mathcal A_k+r_k|^2$, omit $Q_k=0$ since then $P_k=p_k=0$. Equation~\eqref{eq:ent} and $\mathsf d(\mathrm e^{-g}y,Q)=\mathrm e^{-g}\mathsf d(y,Q)-g\,\mathrm e^{-g}y+(1-\mathrm e^{-g})Q$ give
\begin{equation}
 I\leq\sum_k\bigl\langle\mathsf d(|\mathcal A_k+r_k|^2,Q_k)\bigr\rangle+\tfrac12GA+\kappa G+\tfrac16G^2A .
 \label{eq:norm}
\end{equation}
Indeed $\sum_kP_k=1$ and $\sum_k Q_k\le1+A+\kappa$, so normalization adds at most $-A+(1+A+\kappa)\langle1-\mathrm e^{-g}\rangle$. Use $\langle1-\mathrm e^{-g}\rangle\le A-A^2/2+G^2A/6$ and the simpler bound $A$ in the terms multiplied by $A+\kappa$.
For complex $\mathcal A,r$ and $Q>0$, the second derivative of $\mathsf d(|\mathcal A+sr|^2,Q)$ on $0\le s\le1$ away from zeros is at most $|r|^2[4+2\ln^+\!\frac{(|\mathcal A|+|r|)^2}Q]$, with $\ln^+=\max\{0,\ln\}$. At zeros the first derivative extends continuously by zero and the logarithmic singularity is integrable. Thus
\begin{equation}
 \mathsf d(|\mathcal A+r|^2,Q)\leq\mathsf d(|\mathcal A|^2,Q)+2\Rea(\mathcal A^*r)\ln\frac{|\mathcal A|^2}Q+|r|^2\Bigl[2+\ln^+\!\frac{(|\mathcal A|+|r|)^2}Q\Bigr].
 \label{eq:taylor}
\end{equation}
Take the linear term to be zero at $\mathcal A=0$. Summing and averaging the last two terms gives $T_1,T_2$. Since $\sum_k\langle\mathsf d(p_k,Q_k)\rangle\leq \mathcal I+\kappa$, we have $I\leq \mathcal I+T_1+T_2+\delta$ with $\delta=\kappa+\frac12GA+\kappa G+\frac16G^2A$.

\textit{Linear term.} Cauchy--Schwarz gives $T_1\leq2\sqrt{\langle\tau_g\rangle M}$ with $M=\sum_k\langle p_k\ln^2(p_k/Q_k)\rangle$. With $y=|\mathcal A_k|/\sqrt{Q_k}$ we have $y|\ln y|\leq|1-y|\,(1+\ln^+y)$, hence $p_k\ln^2(p_k/Q_k)\leq4(\sqrt{Q_k}-|\mathcal A_k|)^2(1+\ln^+y)^2$. As $\langle|\mathcal A_k|\rangle\geq|\Ab_k|$,
\begin{equation}
 \bigl\langle(\sqrt{Q_k}-|\mathcal A_k|)^2\bigr\rangle\leq(\sqrt{Q_k}-|\Ab_k|)^2+V_k\leq2V_k+\omega_k .
\end{equation}
For $y>1$ moreover $|\mathcal A_k|-\sqrt{Q_k}\leq|z_k|$ and $y^2\leq1+|z_k|^2/V_k$ by Cauchy--Schwarz, so $\ln y\leq\frac12\ell_k$ with $\ell_k=\ln(1+|z_k|^2/V_k)$. Separating the constant term in $(1+\ln^+y)^2$ gives
\begin{equation}
 M\leq4\kappa+\sum_k\bigl\langle|z_k|^2\,[(2+\ell_k)^2+4]\bigr\rangle\leq4\kappa+W\bigl[(3+\ln(1+s_0))^2+5\bigr]
\end{equation}
by Eq.~\eqref{eq:tail} and $\ln(1+s_0\mathrm e^E)\leq\ln(1+s_0)+E$. Equation~\eqref{eq:means} gives $1+s_0\leq2x/(1-\nu)$. To estimate the square root, put $b=3.7>3+\ln2$ and $h=-\ln(1-\nu)$. The inequality $\ln v\leq(v-1)/\sqrt v$ for $v\geq1$ follows by differentiation. Thus $h\leq\nu/\sqrt{1-\nu}$ and
\begin{equation}
 (1-\nu^2)[(b+h)^2+5]\leq b^2+5+2b\sqrt{32/27}\,\nu-(b^2+3)\nu^2
 \leq b^2+5+\frac{32b^2}{27(b^2+3)}<4.45^2 ,
\end{equation}
where $(1+\nu)^2(1-\nu)\leq32/27$. Adding $z$ to the first coordinate of $(b+h,\sqrt5)$ increases its norm by at most $z$. Since $\langle\tau_g\rangle\leq GA/[2(1-G/3)]$,
\begin{equation}
 T_1\leq\sqrt G\,A\,\Bigl(\frac2{1-G/3}\Bigr)^{1/2}\Bigl[(\ln x+4.45)^2+\frac{4\kappa}A\Bigr]^{1/2}.
 \label{eq:T1}
\end{equation}

\textit{Quadratic remainder.} As $Q_k\geq|\Ab_k|^2+\frac{GA}{2\sD}|c_k|^2+\tilde\omega_k$ and $|z_k|^2\leq4G|c_k|^2$, Cauchy--Schwarz gives
\begin{equation}
 \frac{(|\mathcal A_k|+|r_k|)^2}{Q_k}\leq1+\frac{8x}G+\frac{|r_k|^2}{\tilde\omega_k}\leq\Bigl(1+\frac{8x}G\Bigr)\Bigl(1+\frac{|r_k|^2}{\tilde\omega_k}\Bigr).
\end{equation}
When a denominator vanishes the corresponding numerator vanishes as well, and we omit that term.

Let $r=\sum_{j\geq2}\eta_j$ collect the higher sectors of $\mathrm e^{g/2}\ket\alpha$, so $|\eta_j|^2=g^j/j!$ and $r_k=\langle f_k|r\rangle$. For $g>0$ put $\psi=r/\sqrt{\tau_g}$, $u_k=|\langle f_k|\psi\rangle|^2$, $v_k=\tilde\omega_k$. We claim
\begin{equation}
 \sum_k u_k\ln(u_k/v_k)\leq-\langle\psi|\ln\Omega|\psi\rangle .
 \label{eq:log-comparison}
\end{equation}
For real $b_k$ set $w=\sum_k b_k f_k\langle f_k|\psi\rangle$. Frame synthesis is contractive, so $\|w\|^2\leq\sum_k u_k b_k^2$. Cauchy--Schwarz gives $\|\sqrt\Omega w\|^2\leq\sum_k v_k b_k^2$ since $\sum_k u_k=1$. Maximize $2\Rea\langle\psi|w\rangle-\sum_k(v_k+s u_k)b_k^2$ over $b_k$ and bound by the maximum of $2\Rea\langle\psi|w\rangle-\langle w|(\Omega+s\id)|w\rangle$ over all $w$. This gives
\begin{equation}
 \sum_k\frac{u_k^2}{v_k+s u_k}\leq\langle\psi|(\Omega+s\id)^{-1}|\psi\rangle,\qquad s>0 .
\end{equation}
Subtract $1/(1+s)$ and integrate over $s>0$. The finite sum has $v_k>0$ wherever $u_k>0$, and $0<\Omega\le\id$ on occupied sectors permits sectorwise integration, proving Eq.~\eqref{eq:log-comparison}.

Thus $\ln(1+y)\le\ln y+1/y$ gives $\sum_k|r_k|^2\ln(1+|r_k|^2/\tilde\omega_k)\le\tau_g\ln\tau_g-\langle r|\ln\Omega|r\rangle+\Tr\Omega$, with zero on the left at $g=0$. Since $\Tr\id_j\le\sD^j$ and $G\ge A$, the first two terms are at most $\sum_{j\ge2}\frac{g^j}{j!}[j\ln x+\ln(j!\,\tau_g/G^j)]\le(g/G)\mathsf f$, using $\tau_g\le\tau_G$ and $j!\,\tau_G\ge G^j$. Averaging gives
\begin{equation}
 T_2\leq\frac{GA}{2(1-G/3)}\Bigl[2+\ln\Bigl(1+\frac{8x}G\Bigr)\Bigr]+\frac AG(\mathsf f+\tau_G),\qquad\mathsf f=\sum_{j\geq2}\frac{G^j}{j!}\Bigl[j\ln x+\ln\frac{j!\,\tau_G}{G^j}\Bigr] .
 \label{eq:T2}
\end{equation}

\textit{Information in the counts.} Observe independent Poisson processes of rates $p_k$ conditional on the word. Given totals, arrival times are uniform order statistics independent of the word. Let $\pi_s$ be the posterior at time $s$. For any prior $\pi$ put $q_k=\langle p_k\rangle_\pi$, $\mathcal I(\pi)=\sum_k\Ent_\pi p_k$ and
\begin{equation}
 \mathcal L(\pi)=\sum_{k,l}\mathsf d(\langle p_k p_l\rangle_\pi,q_k q_l).
 \label{eq:two}
\end{equation}
Omit dark ports ($q_k=0$). For any finite list of rates, the first two time derivatives of the information are $\mathbb E\mathcal I(\pi_s)$ and $-\mathbb E\mathcal L(\pi_s)$. Thus at unit time
\begin{equation}
 I_{\rm int}=\mathcal I-\int_0^1(1-s)\,\mathbb E\mathcal L(\pi_s)\,\dd s .
 \label{eq:exact}
\end{equation}

To prove both derivatives, let $w_N$ list joint probabilities of each word and count vector $N$ at time $s$. With $p_l w$ denoting componentwise multiplication by port rates, $w_N'=\sum_l p_l(w_{N-e_l}-w_N)$ and $w_{N+e_l}=s p_l w_N/(N_l+1)$, setting negative counts to zero weight. For $F(w)=|w|_1 H(w/|w|_1)$ and $F(0)=0$, shifting the incoming index and using homogeneity gives
\begin{equation}
 \frac{\dd}{\dd s}\mathbb E H(\pi_s)
 =\sum_{N,l}\bigl[F(p_l w_N)-\nabla F(w_N)\cdot(p_l w_N)\bigr].
 \label{eq:posterior}
\end{equation}
Indeed $\nabla F(w_{N+e_l})\cdot p_l w_N=F(p_l w_N)$ for nonzero arrivals. Work on each fixed support for $s>0$. For $H(\pi)=\sum_i\pi_i\ln\pi_i$ the bracket equals $|w_N|_1\Ent_{\pi_s}p_l$. For $H(\pi)=\sum_k q_k\ln q_k$ it equals $|w_N|_1\sum_k\mathsf d(\langle p_kp_l\rangle_{\pi_s},q_kq_l)$ at that count. The remaining term in $\mathcal I(\pi_s)$ has constant expectation. Nonzero posteriors and positive $q_k$ have logarithms of size $O(1+\sum_l N_l)$ uniformly on $0<s\le1$, since the common powers of $s$ cancel and the set of rates is finite. Factorial tails thus justify differentiation for $s>0$ and continuity gives the right limits at zero.

\textit{Information shared by the counts.} We claim that under any prior $\pi$ of mean signal energy $a$,
\begin{equation}
 \mathcal L(\pi)\leq G\,a\,\Bigl(40+2\ln\frac{\sD G}a\Bigr) .
 \label{eq:Lbound}
\end{equation}
Concavity in $a$ and the tower property then give $\mathcal I-I_{\rm int}\leq(20+z)GA$ by Eq.~\eqref{eq:exact}.

Use Eq.~\eqref{eq:means} under $\pi$ with $a$ in place of $A$. If $W=0$ then $\mathcal L=0$. Otherwise omit dark outputs. Set $\cos\vartheta_k=|\Ab_k|/\sqrt{q_k}$, $\sin\vartheta_k=\sqrt{V_k/q_k}$, $\rho_k=2\Rea(\Ab_k^*z_k)/|\Ab_k|$ and $\gamma_k=(|z_k|^2-V_k)/\sqrt{V_k}$ (zero for vanishing denominators). Then $(p_k-q_k)/\sqrt{q_k}=\rho_k\cos\vartheta_k+\gamma_k\sin\vartheta_k$ and $\mathcal L=\sum_{kl}q_kq_l\,\phi(x_{kl})$ with $\phi(t)=(1+t)\ln(1+t)-t$ and
\begin{equation}
 \sqrt{q_kq_l}\,x_{kl}=\underbrace{\cos\vartheta_k\cos\vartheta_l\langle\rho_k\rho_l\rangle+\cos\vartheta_k\sin\vartheta_l\langle\rho_k\gamma_l\rangle+\sin\vartheta_k\cos\vartheta_l\langle\gamma_k\rho_l\rangle}_{\sqrt{q_kq_l}\,y_{kl}}+\underbrace{\sin\vartheta_k\sin\vartheta_l\langle\gamma_k\gamma_l\rangle}_{\sqrt{q_kq_l}\,w_{kl}} .
\end{equation}
In particular $x_{kl}=\langle p_kp_l\rangle/(q_kq_l)-1\geq-1$. For real random variables $X$ we have $\sum_k\langle\rho_kX\rangle^2\leq4\,|\langle\beta X\rangle|^2$. With $X=\rho_l$ and $X=\gamma_l$ this gives
\begin{equation}
 \sum_{kl}\langle\rho_k\rho_l\rangle^2\leq4W\sum_l\langle\rho_l^2\rangle\leq16W^2,\qquad\sum_{kl}\langle\rho_k\gamma_l\rangle^2\leq4\sum_l\frac{|\langle\beta|z_l|^2\rangle|^2}{V_l}\leq4B^2W .
\end{equation}
The three squared trigonometric factors in $y_{kl}$ sum to at most one, so $\sum_{kl}q_kq_l\,y_{kl}^2\leq16W^2+8B^2W$.
Use the convex majorant $\Phi$ equal to $\phi$ for $t\ge0$ and to $t^2$ for $t<0$. Since $\Phi(t)\le t^2$, convexity with weights $4/5$ and $1/5$ gives $\phi(y+w)\le\tfrac54 y^2+\tfrac15\Phi(5w)$.
Put $Z=Z_{kl}=\langle|z_k|^2|z_l|^2\rangle$, $v=V_kV_l$ and $q=q_kq_l$. Then $qw_{kl}=Z-v$ and $q\ge v$. For $Z<v$, $q\Phi(5w_{kl})/5\le5v$, totaling at most $5W^2$. Terms with $v=0$ vanish. For $Z\ge v>0$, decreasing $q$ to $v$ can only increase the perspective $q\Phi(5(Z-v)/q)$. As $(v+5(Z-v))/5\le Z$, this gives $q\Phi(5w_{kl})/5\le\mathsf d(Z,v)+Z\ln5$. By convexity with weights proportional to $|z_l|^2$,
\begin{equation}
 \sum_{kl}\mathsf d(Z_{kl},V_kV_l)\leq\sum_{kl}\bigl\langle|z_l|^2\,\mathsf d(|z_k|^2,V_k)\bigr\rangle\leq B^2\sum_k\Ent|z_k|^2\leq B^2W\ln\frac{\sD B^2}W ,
\end{equation}
using $|z_k|^2\le|c_k|^2B^2$ and concavity of the logarithm. Since $\sum_{kl}Z_{kl}=\langle|\beta|^4\rangle\le B^2W$,
\begin{equation}
 \mathcal L\leq25W^2+10B^2W+B^2W\ln\frac{5\sD B^2}W .
\end{equation}
With $W=(1-\nu^2)a$, $B^2\leq(1+\nu)^2G$ and $a\leq G$ this is at most $Ga$ times
\begin{equation}
 25(1-\nu^2)^2+(1+\nu)^3(1-\nu)\Bigl[10+\ln\frac{5(1+\nu)}{1-\nu}+\ln\frac{\sD G}a\Bigr] .
\end{equation}
The coefficient $(1+\nu)^3(1-\nu)$ is at most $27/16<2$. For the remaining terms use $b_0=93/8>10+\ln5$ and $\ln[(1+\nu)/(1-\nu)]\leq2\nu/\sqrt{1-\nu^2}$. The logarithmic term after multiplication is bounded by $2\nu(1+\nu)^2$. Expanding and using $\nu^4\leq\nu^3$ gives at most
\begin{equation}
 25+b_0+(2b_0+2)\nu-46\nu^2-(3b_0-27)\nu^3<40.
\end{equation}
For the last inequality use $\nu^3\geq3\nu/16-1/32$ (the tangent at $1/4$) and maximize the resulting quadratic. This proves Eq.~\eqref{eq:Lbound}, with the value zero at $a=0$.

\textit{Adding the errors.} Put $d=1/[2(1-G/3)]$, $e=1/(1-G/2)$, $h=1/2+d$, and $c=h(1+G)+1/2+G/6$. Comparing consecutive terms of the exponential series gives $\tau_G\leq dG^2$ and $G(\mathrm e^G-1)\leq eG^2$. Thus $\kappa\leq hGA$ and $\delta\leq cGA$. For the weights $b_j=G^j/(j!\tau_G)$, $j\geq2$, comparison with the distribution $2^{1-j}$ gives $-\sum b_j\ln b_j\leq\sum b_j(j-1)\ln2$ by $\ln y\leq y-1$. Hence $\mathsf f\leq(z+\ln2)G(\mathrm e^G-1)-\tau_G\ln2$. By Eqs.~\eqref{eq:T1} and~\eqref{eq:T2} and $1+8x/G\leq9x/G$,
\begin{equation}
 \frac{I-I_{\rm int}}{At}\leq
 2\sqrt d\sqrt{(z+4.45)^2+4hG}
 +t\left[20+z+c+d\left(3+z+\ln\frac9{2G}\right)+e(z+\ln2)\right].
 \label{eq:total}
\end{equation}
Since $G<1/9$, $d\leq27/52$, $e\leq18/17$ and $c<1.66$. The first term is at most $6.5+1.45z$. In the second increase $t$ to $u$ of Eq.~\eqref{eq:small-t} ($-t\ln t$ increases up to $1/3$), then use $u\geq1/6$ in the logarithm. This bounds the second term by $u(27+2.6z)$. Subtracting both bounds from $12+3z$ leaves $(12+2.9z+2.05z^2)/(12+3z)>0$. This uniform margin permits a sufficiently fine finite grouping in Eq.~\eqref{eq:explicit}.
\end{proof}

\subsection{Relative loss and the common first-order term}\label{sec:relative}

Scale a fixed nonconstant alphabet with positive priors by $\sqrt G$. Lemma~\ref{thm:light} gives $I_*=O(G)$. Displacing a distinguishing mode by a suitable multiple of $\sqrt G$ separates two click probabilities at order $G$. Thus $I_*=\Theta(G)$ and the fractional loss is $O(\sqrt G)$ with an alphabet- and prior-dependent constant.

For fixed $\sD$ the refined measurement also satisfies $I\ge \mathcal I-O(G^{3/2})$. Interpolate $b_k(s)=\mathcal A_k+s\Delta_k$, $0\le s\le1$, from $\mathcal A_k$ to $\langle f_k|\alpha\rangle$. The photon expansion gives $\sum_k|\Delta_k|^2=O(G^2)$. Put
\begin{equation}
 H_k^2=\sum_{j\geq2}\frac{(2G)^j}{j!}\langle f_k|\id_j|f_k\rangle,\qquad
 h_k=G|a_k|+\sqrt G\,|c_k|+H_k .
\end{equation}
Cauchy--Schwarz with weights $2^{-j}$ gives $|r_k|\le H_k$, so $|b_k(s)-a_k|\le h_k$ and $\sum_k h_k^2=O(G)$ since $\Tr\id_j\le\sD^j$. For $Y=|b_k(s)|^2$, $q=\langle Y\rangle>0$, both $\sqrt Y$ and $\sqrt q$ are within $h_k$ of $|a_k|$. Thus $\sqrt Y|\ln(Y/q)|\le4h_k$ for $Y\le q$ and $\ln(Y/q)\le4h_k/\sqrt q$ otherwise, by $\ln u\le u-1$. Averaging gives $\langle Y\ln^2(Y/q)\rangle\le32h_k^2$, with zero contribution at $q=0$. Differentiate $\Ent Y$ to get $2\Rea\langle b_k(s)^*\Delta_k\ln(Y/q)\rangle$, extended continuously at zeros. Sum, apply Cauchy--Schwarz and integrate. For the counters Eq.~\eqref{eq:exact} gives $I_{\rm int}\le\mathcal I$.

Ports with $a_k=0$ give direct detection. For $|a_k|^2\gg G|c_k|^2$ the homodyne limit in Sec.~\ref{sec:optical} applies.

\subsection{Why the dimension enters the bound}\label{sec:dimension}

Fix $G>0$ and use $\alpha=\sqrt G\,\varepsilon$. For an odd prime $\sD$, take the uniform code
$\varepsilon_l=\sD^{-1/2}\exp[2\pi\mathrm i(bl^2+kl)/\sD]$, $0\le l,k<\sD$, $0\le b<\mathsf N=\lceil\sD/16\rceil$. Each $b$ gives an orthonormal basis. For distinct $b$ the squared overlaps are $1/\sD$ (square the sum and sum first at fixed index difference). All $\sD$ bases together with the standard basis form a complex projective $2$-design~\cite{klappenecker2005mutually}. Thus $\sum|(c,\varepsilon)|^4\le2|c|^4$ over our code for any $c\in\mathbb C^{\sD}$.

At one port absorb the common component $l=0$ into the reference. Pad the remaining row $c'$ by zero there. Then $z=(c',\varepsilon)$ has mean zero, $V=\langle|z|^2\rangle=|c'|^2/\sD$ and $\langle|z|^4\rangle\le2|c'|^4/(\sD\mathsf N)\le32 V^2$. For $p=|\bar{\mathcal A}+\sqrt G\,z|^2$, $V=0$ gives zero information. Otherwise $\Ent p\le\Var p/\langle p\rangle$ gives
\begin{equation}
 \Ent p\leq\frac{\langle(2\sqrt G\,\Rea(\bar{\mathcal A}^*z)+G|z|^2)^2\rangle}{|\bar{\mathcal A}|^2+GV}\leq8\,GV+\frac{2\,G\langle|z|^4\rangle}V\leq\frac{72\,G|c'|^2}{\mathsf D} .
\end{equation}
Summing by Eq.~\eqref{eq:passive} and using the product bound of Sec.~\ref{sec:optical} gives at most $72G$ nats for any fixed network and reference energy.

A general receiver finds exactly two photons with probability $\mathrm e^{-G}G^2/2$ for every word. The conditional states $\varepsilon\otimes\varepsilon$ form the $M=\sD\mathsf N$ columns of $T$. With $\Gamma=T^\dagger T$, the columns of $T\Gamma^{-1/2}$ (inverse on the support) give effects summing to the projection onto their span. The overlap matrix is $\sqrt\Gamma$. Each row of $\Gamma$ has squared off-diagonal norm $(\mathsf N-1)/\sD\le1/16$. Since $2\sqrt y-3y+y^2=\sqrt y(\sqrt y-1)^2(\sqrt y+2)$ for $y\ge0$, the diagonal of $\sqrt\Gamma\ge(3\Gamma-\Gamma^2)/2$ is at least $1-1/32$. Each success probability is thus at least $15/16$. Given the decoded label, the error flag costs at most $\ln2$ nats and only an error leaves uncertainty, at most $\ln(M-1)$. The information is therefore at least $\mathrm e^{-G}G^2[(15/16)\ln(\sD^2/16)-\ln2]/2$, requiring logarithmic dimension dependence.

\section{An information bound for one block}\label{sec:light}

\begin{lemma}[one block]\label{thm:light}
Under the hypotheses of Theorem~\ref{thm:weak}, every measurement gives at most $A\varphi(\nu)\leq A(2+\ln\nu)$ nats, where $\nu=\sD G/A$ and
\[
 \varphi(r)=\ln r+\frac{(\ln r)^2}{r-1-\ln r}
 \quad(0<r\ne1),\qquad \varphi(1)=2 .
\]
For $A=0$ every word is vacuum and the information is zero.
\end{lemma}

\begin{proof}
For $r>0$ we show $0<r\varphi'(r)<1$ and concavity of $\mathrm e^\varphi$. Integrating the first bound gives the second inequality of the lemma. Put $t=\ln r$, $b=\mathrm e^t-1-t$. The analytic extension of $b/t^2$ at zero has value $1/2$, giving $\varphi'(1)=1/3$. For $t\ne0$,
\[
 \varphi-1=\frac{t\mathrm e^t-\mathrm e^t+1}{b}>0,\quad
 r\varphi'=\frac{\mathrm e^t[4\sinh^2(t/2)-t^2]}{b^2}>0,\quad
 1-r\varphi'=\frac{t}{b^2}\big[t(\mathrm e^t+1)-2(\mathrm e^t-1)\big]>0 .
\]
The numerator of the first fraction is $\int_0^t s\mathrm e^s\,\dd s$, also the derivative of the last bracket. Direct differentiation gives
\[
 r^2\mathrm e^{-\varphi}(\mathrm e^\varphi)''
 =-\frac{2(\varphi-1)\mathrm e^t}{b^3} f(t),\qquad
 f(t)=\mathrm e^t+(1+2t+t^2/2)\mathrm e^{-t}-2-2t+t^2/2-t^3/2 .
\]
Since $f^{(j)}(0)=0$ for $0\le j\le3$ and $f^{(4)}(t)=\mathrm e^{-t}(\mathrm e^{2t}-1-2t+t^2/2)\ge0$, we have $f(t)\ge0$ on both half-lines. Continuity gives concavity also at $r=1$.

\textit{Summing the photon sectors.}
Fix a word of energy $a$ with photon components $\chi_j$ and one measurement effect $E$. Put $S_j=E^{1/2}\sum_{k\ge j}\chi_k$, so $P=\|S_0\|^2$ is the outcome probability. For vectors $S,S'$ and $\tau>-1$,
\[
 \tau\|S-S'\|^2\ge\ln(1+\tau)\|S\|^2-\varphi(1+\tau)\|S'\|^2 .
\]
For $\tau\ne0$ the difference is $\|bS-\tau S'\|^2/b$ with $b=\tau-\ln(1+\tau)$, and the case $\tau=0$ is immediate.
Let $\lambda=\varphi'(\nu)$ and $\tau_j=\lambda^j(r\mathrm e^{a-A}-\nu^j)$ for any $r>0$. Since $0<\lambda\nu<1$, we have $1+\tau_j>0$. Concavity at $\nu$ yields for $j\ge1$
\[
 \mathrm e^{\varphi(1+\tau_{j-1})-\varphi(\nu)}
 \le1+\lambda(1+\tau_{j-1}-\nu)
 =1+\tau_j-\lambda(\nu-1)[1-(\lambda\nu)^{j-1}]
 \le1+\tau_j .
\]
Apply the vector inequality to consecutive tails and sum. The term at $j=0$ gives
\[
 (\ln r+a-A)P\le
 \varphi(\nu)\sum_{j\ge1}\|S_j\|^2+
 \sum_{j\ge0}\tau_j\langle\chi_j|E|\chi_j\rangle .
\]
Indeed the interior coefficient $\ln(1+\tau_j)-\varphi(1+\tau_{j-1})$ is at least $-\varphi(\nu)$. Orthogonality and $E\le\id$ give $\sum_{j\ge1}\|S_j\|^2\le\sum_{k\ge1} k\|\chi_k\|^2=a$, with equality after summing over effects by completeness. The boundary term vanishes since $\|S_{N+1}\|\to0$ and $\varphi(1+\tau_N)\to\varphi(1)$.

\textit{A common comparison for all words.}
For the $j$-photon projection $\id_j$ take
$\omega=\mathrm e^{-A}\sum_{j\ge0}(\lambda G)^j\id_j/j!$ and $q=\Tr E\omega$.
Since $\|\chi_j\|^2=\mathrm e^{-a}a^j/j!$ and $a\le G$, the part of the last sum proportional to $r$ is bounded by $rq$. Subtract $(r-1)q$ from $P\ln r$ and maximize over $r>0$ to obtain
\[
 \mathsf d(P,q)\le (A-a)P+\varphi(\nu)\sum_{j\ge1}\|S_j\|^2
       +q-\sum_j(\lambda\nu)^j\langle\chi_j|E|\chi_j\rangle .
\]
Here $q>0$ for $E\ne0$ and the supremum at $P=0$ is a limit. Sum over a finite measurement. Put $\kappa=1-\lambda\nu$. As $\Tr\id_j=\binom{\sD+j-1}j\le\sD^j$, the sum of the $q$ is at most $\mathrm e^{-\kappa A}$, and the last sum over effects and sectors is $\mathrm e^{-\kappa a}$. Averaging over words gives at most $A\varphi(\nu)$ by convexity of the exponential. Equation~\eqref{eq:ent} and finite grouping in Sec.~\ref{sec:signals} finish the proof.
\end{proof}

\section{Three phases in one mode}\label{sec:readout}

Let $\alpha=\sqrt G\,\varepsilon$, with $\varepsilon$ uniform on $1,w,w^2$ and $w=\exp(2\pi\mathrm i/3)$. Write $I_{\rm fix}$ for the optimum (supremum) with fixed interferometry, coherent references and counters, $I_{\rm fb}$ for feedback as in Sec.~\ref{sec:optical}, and $I_*$ for unrestricted measurements.

\subsection{The first correction for an unrestricted measurement}\label{sec:correction}

\begin{proposition}[three phases]\label{prop:phases}
Define $\Phi(\beta,z)=\Ent|\beta+\varepsilon+z\varepsilon^2|^2$, $J=\sup_{\beta\in\mathbb C}\Phi(\beta,0)$ and $F(t)=\Phi(-1/t,0)$ for $0<t\leq1$. There is a unique maximizer $t_*$ of $F$ with $1/4<t_*<1/3$. Put $r_*=1/t_*$. Then
\begin{equation}
 1.05<J=F(t_*)\leq19/18,\qquad C_3=\frac{\sqrt2\,J}{1+t_*}.
 \label{eq:trinecoeff}
\end{equation}
For every $G>0$,
$GJ\exp[-(1+r_*^2)G]\leq I_{\rm fix}\leq GJ$.
As $G\downarrow0$,
\begin{equation}
 I_*=GJ+C_3 G^{3/2}+O(G^2).
 \label{eq:trinequantum}
\end{equation}
\end{proposition}

\begin{proof}
\textit{One count.} For means $|a_k+\sqrt G\,c_k\varepsilon|^2$, Sec.~\ref{sec:optical} gives $I\le GJ\sum_k|c_k|^2\le GJ$. Take amplitudes $\sqrt{G/3}(\varepsilon-r_*w^j)$, $j=0,1,2$, with orthogonal signal and reference columns. The total intensity $(1+r_*^2)G$ is word independent. Keeping only the label when exactly one photon arrives gives the lower bound.

\textit{A common expansion for count rates.}
Write $\beta=-r\mathrm e^{\mathrm i u}$. At zero radius the entropy vanishes. At $0<r<1$ it equals $r^2$ times its value at $1/r$ by homogeneity, for any prior. Take $r\ge1$, $t=1/r$, $\mu=1+r^2$, $x=r/\mu$ and $\theta=u-\arg\varepsilon$. Then $Y=|\beta+\varepsilon|^2=\mu(1-v)$ with $v=2x\cos\theta$. For $h(v)=(1-v)\ln(1-v)+v$,
\begin{align}
 \Ent_pY&=\mu[\langle h(v)\rangle_p-h(\langle v\rangle_p)],\qquad
 \mu h(v)=2-\mu\ln(1+t^2)+a_1\cos\theta+\sum_{k\ge2} f_k\cos(k\theta),\nonumber\\
 a_1&=2\ln(1+t^2)/t-t,\qquad
 f_k=\frac{2t^{k-2}}{k(k-1)}-\frac{2t^k}{k(k+1)} .\label{eq:commonrate}
\end{align}
Indeed insert $\ln(1-2t\cos\theta+t^2)=-2\sum_{k\ge1}t^k\cos(k\theta)/k$ for $t<1$ and multiply out. Absolute summability with a common $O(k^{-2})$ bound gives the formula at $t=1$, including a dark port. All coefficients of nonzero frequencies are nonnegative, since $\ln(1+t^2)\ge t^2/(1+t^2)$. In the sum from any $k=m\ge2$ the first positive monomials of $f_m,f_{m+1}$ alone bound the tail above. Each later positive monomial is smaller than the magnitude of the negative one two indices earlier.

At the uniform prior only multiples of three survive and $\langle v\rangle=0$. Hence $u=0$ maximizes the rate. With $A=(1-t)^2$, $B=1+t+t^2$, $C=1+t^2$ the intensities there are $(A,B,B)/t^2$. Summing the surviving terms gives
\[
 F(t)=2-\frac{C\ln C}{t^2}+\frac t3
 -2\sum_{k=1}^\infty t^{3k}
 \left[\frac1{3k(3k+1)}-\frac{t}{(3k+2)(3k+3)}\right].
\]
Here $F(0)=1$ by continuity. On $0<t<1$ the derivative of $C\ln C/t^2$ is $2t\int_0^1 v/(1+t^2v)\,\dd v$. Each subtracted term with $n=3k$ has derivative
\[
 2t^{n-1}\left[\frac1{n+1}-\frac{(n+1)t}{(n+2)(n+3)}\right].
\]
This increases since $(n-1)(n+2)(n+3)>n(n+1)^2$. The integral expression has derivative at least $(1-t^2)/(1+t^2)^2$, so $F''\le-0.48$ up to $t=1/2$. On $[1/2,1)$ the $n=3$ term alone contributes $-(t-4t^2/5)\le-0.2$ to $F''$. Thus $F''\le-0.2$ throughout $(0,1)$.

The unique root $t_*$ of $F'$ lies in $(0.3110263106,0.3110263107)$. Indeed $3t^3 F'(t)=2(t-1)\ln A-(4+2t)\ln B+6\ln C$ changes sign from positive to negative across this interval. Here and below, with $v=(y-1)/(y+1)$,
\[
 \left|\ln y-2\sum_{j=0}^{19}\frac{v^{2j+1}}{2j+1}\right|
 \leq\frac{2|v|^{41}}{41(1-v^2)}
 \qquad(y>0).
\]
Substitution in $J=(t_*^{-2}-1)[\ln(1+t_*^2)-(2/3)\ln(1-t_*^3)]$ gives $J_-=1.05236<J<1.05237=J_+$ and $C_3>1.1351$. All comparisons precede rounding.

The maximizers in the plane are precisely $-r_*w^j$. The loss near each is at least quadratic in distance by $F''(t_*)<0$ and the angular loss $f_3(1-\cos 3u)$ from the third harmonic alone.

\textit{Interfering with two photons.} For $\beta\in\mathbb C$ with $|\beta|^2G\leq1$, a phase $\chi$, and $j=0,1,2$ let
\begin{equation}
 f_j=\frac1{\sqrt3}\bigl(\beta^*\sqrt G\,\ket0+w^j\ket1+\mathrm e^{-\mathrm i\chi}w^{2j}\ket2\bigr) , \label{eq:probe}
\end{equation}
in the photon number basis. Since $1+w+w^2=0$, the effects $\ket{f_j}\bra{f_j}$ sum to $|\beta|^2G\ket0\bra0+\ket1\bra1+\ket2\bra2$. Complete with the remaining vacuum weight and the projection onto higher sectors, both uninformative. Each label has probability $\frac G3\mathrm e^{-G}|\beta+\varepsilon'+\mathrm e^{\mathrm i\chi}\sqrt{G/2}\,\varepsilon'^2|^2$ for $\varepsilon'=w^{-j}\varepsilon$. Thus the information is $G\mathrm e^{-G}\Phi(\beta,\mathrm e^{\mathrm i\chi}\sqrt{G/2})$.

Take $\beta=-r_*$ and $\chi=0$. Write $Y=|\beta+\varepsilon|^2$ and $\kappa=\ln\langle Y\rangle-\langle\ln Y\rangle$. Stationarity in the real and imaginary parts of $\beta$ gives $\langle\varepsilon\ln Y\rangle=\kappa\beta$. Expanding $Y$ in the entropy then gives $J=(r_*^2-1)\kappa$. Since $\varepsilon^2=\varepsilon^*$,
\begin{equation}
 \left.\frac{\dd}{\dd u}\Phi(\beta,u\mathrm e^{\mathrm i\chi})\right|_{u=0}
 =2\Rea\left[\mathrm e^{\mathrm i\chi}
 \left(\beta^*\langle\varepsilon^*\ln Y\rangle+\langle\varepsilon\ln Y\rangle\right)\right]
 =2\kappa(r_*^2-r_*)\cos\chi .
 \label{eq:derivative}
\end{equation}
At $\chi=0$ this derivative equals $\sqrt2\,C_3$. All three intensities at $u=0$ are positive. Thus Eq.~\eqref{eq:probe} gives the lower expansion in Eq.~\eqref{eq:trinequantum} on taking $u=\sqrt{G/2}$.

\textit{Uniform upper bound.} For some finite $L$,
\begin{equation}
 \Phi(\beta,z)\leq J+\sqrt2\,C_3|z|+L|z|^2
 \quad(\beta,z\in\mathbb C).
 \label{eq:envelope}
\end{equation}
At distance $d$ from a maximizer for $z=0$, positivity of the three intensities gives a smooth expansion for small $d,|z|$. The quadratic loss, rotation and Eq.~\eqref{eq:derivative} bound it by $J-a d^2+(\sqrt2 C_3+b d)|z|+c|z|^2$ with $a>0$ and finite $b,c$. Complete the square.

The intensity is $q+2\Rea(\lambda\varepsilon)$ with $q=|\beta|^2+1+|z|^2$, $\lambda=\beta^*+z+\beta z^*$ and variance $2|\lambda|^2$. For $|z|\le1$ the relative fluctuation is uniformly $O(1/|\beta|)$ at infinity. Expansion about $q$ gives $\Phi=|\lambda|^2/q+O(1/|\beta|)\to1<J$ as $|\beta|\to\infty$, $z\to0$. Elsewhere away from the maxima, compactness gives a strict gap for small $|z|$, including dark outcomes. For $|z|$ bounded away from zero use $\Phi\le2|\lambda|^2/q\le6(1+|z|^2)$ and increase $L$.

Group the photon numbers modulo three. For signal energy $s$ write
\begin{equation}
 \ket{\sqrt s\,\varepsilon}=\sum_{k=0}^2\varepsilon^k\ket{\psi_k(s)},\qquad
 p_k(s)=\|\psi_k(s)\|^2=\mathrm e^{-s}\sum_{n\equiv k\ ({\rm mod}\ 3)}\frac{s^n}{n!}.
 \label{eq:residues}
\end{equation}
On this orthogonal span refine as in Sec.~\ref{sec:signals}. At $s=G$ each outcome amplitude is $a_i+b_i\varepsilon+c_i\varepsilon^2$. Scaling by $b_i$ in Eq.~\eqref{eq:envelope} bounds its intensity entropy by $J|b_i|^2+\sqrt2\,C_3|b_i c_i|+L|c_i|^2$, also valid for $b_i=0$ by phase permutation if $L\ge J$. Since $\sum_i|b_i|^2=p_1(G)$ and $\sum_i|c_i|^2=p_2(G)$, Cauchy--Schwarz gives $I_*\le Jp_1+\sqrt2\,C_3\sqrt{p_1p_2}+Lp_2$. Now $p_1=G+O(G^2)$ and $p_2=G^2/2+O(G^3)$ give the upper expansion.
\end{proof}

\subsection{Optimal feedback in weak light}\label{sec:threefeedback}

At a maximizing reference ratio, silence favors the most nearly canceled phase and a click favors the other two. Both contribute to $K_0$. A pilot biases the initial choice of phase, contributing $K_{\rm p}$ net of its cost. Each count can change the posterior immediately, but the optics can respond only in the next round.

\begin{proposition}[optimal feedback in weak light]\label{prop:threefeedback}
For the three equiprobable phases $1,w,w^2$ of one coherent signal, as $G\downarrow0$,
\begin{equation}
 I_{\rm fb}=GJ+(K_0+K_{\rm p})G^2+O(G^{5/2}),\qquad
 I_*-I_{\rm fb}=C_3G^{3/2}+O(G^2).
 \label{eq:fbexact}
\end{equation}
With $r=r_*$, $\mu=1+r^2$, $x=r/\mu$, $h(v)=(1-v)\ln(1-v)+v$ and $c=\tfrac23\mu[h(2x)-h(-x)]$, define
\begin{equation}
 K_0=\tfrac12[cr+\mu(1+x-J)]\simeq3.35,\qquad
 K_{\rm p}=\frac{c^2}{4(J-1)}\simeq7.68.
 \label{eq:pilotcoef}
\end{equation}
With at most $n$ rounds for fixed $n$, $\limsup_{G\downarrow0}(I-JG)/G^2\le(1-1/n)K_0+K_{\rm p}$. A round fixes all settings and energies from earlier rounds alone, for any number of taps. For counting alone the upper limit is at most $K_0$ if the reference-to-signal amplitude ratios at the counters are uniformly bounded as $G\downarrow0$. Two taps already give a strictly positive second-order gain over $JG$.
\end{proposition}

\begin{proof}
We find the best rate after a click, then bound the energy spent learning a setting~\eqref{eq:pilotcost}, the gain from choosing a phase~\eqref{eq:square} and the cost of a finite number of rounds~\eqref{eq:feedbackcost}. Finally we construct a receiver attaining both contributions.

\pdfbookmark[3]{Rates and the posterior after a click}{proofrates}\textit{Rates at and near the relevant priors.}
Let $u$ be the uniform prior, $p$ a posterior and $m=\langle\varepsilon\rangle_p$. Treat zero-signal taps as random settings. At energy $g>0$ the count mean is $gY$ with $Y=|\beta+\varepsilon|^2$ after absorbing a phase into $\beta$. Section~\ref{sec:optical} bounds information by $gH(p)$, with respective counting and homodyne rates ($|e|=1$)
\[
 H_\beta(p)=\Ent_pY,\qquad H^\infty_e(p)=2\Var_p\Rea(\bar e\varepsilon)
\]
For either setting, $H(p)\le H(u)+7|m|/5$ by the single-tap argument for Eq.~\eqref{eq:biased}, independent of the protocol.

Throughout this proof $r=r_*$, $x=r/\mu$ and $a=J-1>0$. The logarithm bounds in Sec.~\ref{sec:readout} give the rounded values in Eq.~\eqref{eq:pilotcoef}.
In particular $c\ge\mu x^2$ since $h(2x)\ge2x^2$ and $h(-x)\le x^2/2$. At ratio $-r$, one count at vanishing tap energy weights $u$ by $Y/\mu$ and gives $q=(v,(1-v)/2,(1-v)/2)$ with $v=(1-2x)/3$ and mean $-x$. The root bracket in Sec.~\ref{sec:correction} gives $0.31<t_*<1/3$, so $x=t_*/(1+t_*^2)>1/4$.

At this posterior the largest rate is $1+x$, attained by the imaginary quadrature. To see this, let $\beta=l+\mathrm i b$, $B=b^2+l^2-l+1$, $A=B+3l$. The intensities are $A,B\pm\sqrt3 b$. Grouping the last pair gives
\[
 \frac{H_\beta(q)}{1-v}=B f(\sqrt3 b/B)+\frac{\Ent_{(v,1-v)}(A,B)}{1-v},
 \qquad f(z)=\tfrac12[h(z)+h(-z)] .
\]
For $|z|\le1$, $f(z)\le z^2/2+(1-\sqrt{1-z^2})^2/3$. The difference on the right minus the left has zero value and slope at zero and second derivative $(t-1)^2(2t+1)/3$ for $t=(1-z^2)^{-1/2}$, with endpoints by continuity. Since $B\ge b^2+3/4$, $\sqrt{B^2-3b^2}\ge|B-3/2|$. Thus the first term is at most $3(b^2+1/2)/(2B)$.

The second term is at most $3(l^2-l+1/2)/(2B)$. Indeed for $l\ge0$ its second derivative in $A$ at fixed $B$ is $vB/[A(vA+(1-v)B)]\le v/B$ from $A=B$ onward. Its value and slope start at zero, giving $9vl^2/(2B)$, sufficient since $v<1/6$. For $l=-s<0$, put $y=3s/B\le1$. The term is $B[vh(y)-h(vy)]/(1-v)$. The positive series gives $h(y)\le y^2(1+y)/2$ by summing all coefficients from degree three on. Using $v/(1-v)\le1/5$ and $B\ge s^2$ gives the desired bound since $3(s^2+3s)/5\le s^2+s+1/2$. The sum is at most $3/2$, giving $H_\beta(q)\le3(1-v)/2=1+x$. The homodyne limit in Sec.~\ref{sec:optical} gives equality for $e=\mathrm i$.

For any of the three phases $z$, rotation gives the same rate at mean $-xz$. At other means every rate, including the homodyne limit, is at most $1+x+O(|m+xz|)$ uniformly in the setting. Indeed $p_i=(1+2\Rea(\bar\varepsilon_i m))/3$ for $\varepsilon_i=w^i$. At any fixed full-support prior $p'$ the comparison in Eq.~\eqref{eq:ent} gives
\[
 H_\beta(p)\le H_\beta(p')+\sum_i(p_i-p'_i)\mathsf d(Y_i,\langle Y\rangle_{p'}),
 \qquad Y_i=|\beta+\varepsilon_i|^2 .
\]
The coefficients are bounded even for large $|\beta|$ since then the mean grows quadratically and the deviations only linearly. They are Lipschitz on compact disks, as $|s|^2\ln|s|^2$ is continuously differentiable at zero. Taking $p'=u$ and choosing $z$ nearest to $-\beta/r$ gives, for $|\beta|\le R$ and $\rho=|\beta+rz|$,
\begin{equation}
 H_\beta(p)\le H_\beta(u)+c\Rea(\bar z m)+O_R(\rho|m|).
 \label{eq:localrate}
\end{equation}
The linear term follows by symmetry of the two equal intensities at the nearest maximum. At $\rho=0$ the exact change is $c\Rea(\bar z m)-\mu h(2x\Rea(\bar z m))$.

\textit{How quickly can a posterior move?}
Write $g,m,H$ for the current tap energy, preceding posterior mean and rate bound. For $0<G<1/16$, call counting taps with $|\beta|\le4$ ordinary, those with $4<|\beta|\le G^{-1/2}$ intermediate and all other taps strong, including homodyne. All error constants below are independent of the protocol and its depth. For now consider one observation at a time, updating the posterior after each. With $\Delta m$ the increment in its mean, every tap satisfies $\mathbb E[|\Delta m|^2\mid\mathrm{past}]\le10g$. Indeed for posterior $p'$ the squared change is bounded by $(\sum|p'_i-p_i|)^2\le4\sum(\sqrt{p'_i}-\sqrt{p_i})^2\le4D(p'\Vert p)$ by $-\ln y\ge1-y$. The mean divergence is at most $g(J+7/5)$.

Strong taps obey the sharper bound
\begin{equation}
 \mathbb E[|\Delta m|^2\mid\mathrm{past}]
 \le g[1+O(\sqrt G+|m|)].
 \label{eq:sharpvariance}
\end{equation} Let $f_i$ denote the three observation densities or mass functions and $b_i=p_i(\varepsilon_i-m)$. Convexity of the reciprocal gives
\[
 \mathbb E[|\Delta m|^2\mid\mathrm{past}]
 =\int\frac{|\sum_i b_i f_i|^2}{\sum_i p_i f_i}
 \le\sum_k p_k\int\frac{|\sum_i b_i f_i|^2}{f_k}.
\]
For $g>0$, summing the Poisson series gives $\int f_i f_j/f_k=\exp[g(Y_i-Y_k)(Y_j-Y_k)/Y_k]$. Completing the square for homodyne gives $\exp[4g(X_i-X_k)(X_j-X_k)]$, $X_i=\Rea(\bar e\varepsilon_i)$. Both exponents are uniformly $O(g)$, since for strong counters $|Y_i-Y_k|\le4|\beta|$ and $Y_k\ge(|\beta|-1)^2$. The constant cancels as $\sum b_i=0$. The integrated remainder is $O(g^2)$ since $\sum_i|b_i|\le2$. The linear term is $g|\sum b_iY_i|^2\sum p_k/Y_k$ or $4g|\sum b_iX_i|^2$. Now $\sum b_iY_i=\beta+O(|\beta||m|)$, $Y_k\ge(|\beta|-1)^2$, and $\sum b_iX_i=e/2+O(|m|)$, proving the estimate. Zero-cost steps leave the posterior unchanged.

\pdfbookmark[3]{Which prior enters each estimate}{proofbatch}\textit{Rounds and individual observations.}
In round $k$, choose all settings and energies using only the preceding rounds. Write $s_k$ for the sum of the tap energies in the round and $T_k=\sum_{i\le k}s_i$, $T_0=0$. The observations are independent conditional on the input and the earlier rounds. Comparing their joint law with the product of the comparison laws of Sec.~\ref{sec:optical} bounds the round information by
$\sum_{j\ {\rm in}\ k} g_j H_j(p)$
at a \emph{single} prior $p$, the one at the start of the round. This applies to any finite batch. Taking one tap per round covers all finite protocols. If a finite record has no deterministic length bound, first truncate and then pass to the limit by Sec.~\ref{sec:optical}.

Include rounds through the first round with a positive ordinary count, or all rounds if there is none. Denote their ordinary taps by $O$ and their other taps by $L$. All sums over $k$ below refer to these included rounds unless specified. Set $S=\sum_k s_k$ and $B=\mathbb E\sum_{j\in L}g_j$. The inclusion of a round is known before it begins.

\begin{samepage}
For the proof, reveal the $L$ observations first in each included round, then the ordinary ones in a fixed order. Let $\tau$ be the first positive ordinary tap, or $\infty$ if absent. The estimates use the prior at two different times.
\begin{itemize}
\item For rates, use the round-start mean for \emph{every} tap in an included round, even those after $\tau$ in its round.
\item For posterior increments, use the individual pre-tap means through $\tau$ inclusive. This covers all of $L$ and the ordinary taps reached before any ordinary click.
\end{itemize}
Neither convention lets a setting depend on a result of its own round.
\end{samepage}

Let $M$ start at zero and accumulate only the posterior increments at taps in $L$. Write $M_T$ for its final value. Inclusion of each such increment is decided before observing it. Thus $M$ is a martingale in the revealed record, with $\mathbb E|M_T|^2\le10B$ by orthogonality of increments. Short paths can be padded with zeros. At either set of starts, suppose $w_j$ is a nonnegative weight known at that start and $\sum_jw_j\le G$ on each path. Write $M_{j-}$ for the sum at that start. For $d=1,2$, conditioning $M_T$ on each past and using convexity gives
\begin{equation}
 \mathbb E\sum_j w_j|M_{j-}|^d
 \le \mathbb E\left[|M_T|^d\sum_j w_j\right]\le G\mathbb E|M_T|^d .
 \label{eq:predictable}
\end{equation}
For example, take the tap energies with zero weight outside the indicated set. For an ordinary tap $j$ the mask $\mathbf{1}_{j\le\tau}$ asks only whether a previous ordinary tap clicked.

An ordinary zero reweights by $\mathrm e^{-gY_i}$. Expanding the normalized mean gives $\Delta m=-g\beta+O(g|m|+g^2)$ since $\langle\varepsilon Y\rangle_u=\beta$ and $Y_i\le25$. At either set of starts the only untracked observations so far are ordinary zeros. Thus $|m-M|=O(G)$ there. In particular the expected energy-weighted sum of $|m|$ is $O(G\sqrt B+G^2)$.

\textit{Energy near the optimum.}
It suffices to consider $I\ge JG-CG^2$ for a fixed sufficiently large $C$ by Proposition~\ref{prop:phases}. The probability of a positive ordinary count in an included round is at most $25s_k$ given its past. Hence $\Pr(\tau<\infty)\le25G$, and the expected information in later rounds is $O(G^2)$ by the uniform rate bound. Subtract the included round bounds from $JG$ to get
\[
 J\mathbb E(G-S)+\mathbb E\sum_{j\in O\cup L}g_j[J-H_j(u)]
 \le C_1G^2+C_2 G\sqrt B .
\]
On $L$ the rate at $u$ is at most $F(1/4)$ by Sec.~\ref{sec:readout}, including the homodyne limit. Thus $\delta B\le C_1G^2+C_2G\sqrt B$ with $\delta=J-F(1/4)>0$. Dividing by $G^2$ bounds $\sqrt B/G$. On $O$, compactness and the quadratic maxima give $J-H_j(u)\ge c_0\rho_j^2$ for a fixed $c_0>0$. We conclude that
\begin{equation}
 \begin{aligned}
 B+\mathbb E(G-S)+\mathbb E\sum_Og\rho^2&=O(G^2),\\
 \mathbb E\sum g|m|^2&=O(G^3),&
 \mathbb E\sum_L g|m|&=O(G^{5/2}).
 \end{aligned}
 \label{eq:pilotcost}
\end{equation}
The second line holds at either set of starts. Its first estimate follows from Eq.~\eqref{eq:predictable} and $|m-M|=O(G)$. For the last, multiply the square root of that estimate by $\sqrt B$ using Cauchy--Schwarz.

\pdfbookmark[3]{Signal cost of choosing the phase}{proofphase}\textit{The cost of selecting a phase.}
Write $M_T=M_s+M_i$ for the final sums of strong and intermediate increments. Let $B_s$ be the expected included strong energy. Summing Eq.~\eqref{eq:sharpvariance} at individual starts and using Eq.~\eqref{eq:pilotcost} yields
\[
 \mathbb E|M_s|^2\le B_s+O(\sqrt G B_s)+O(G^{5/2})
                 =B_s+O(G^{5/2}).
\]
Intermediate taps may have appreciable variance but their increments are small in mean modulus. For counts, $\mathbb E[|\Delta m|\mid\mathrm{past}]\le8g|\beta|$. Indeed subtract the Poisson law of mean $g(1+|\beta|^2)$ from each $f_i$ in $\sum_i b_i f_i$ and sum absolute values. The derivative of each mass in the mean is the preceding mass minus itself. The sum of absolute derivatives is at most two, the change in mean is at most $2g|\beta|$, and $\sum_i|b_i|\le2$. Hence $\mathbb E|M_i|\le8B/\sqrt G=O(G^{3/2})$.

For the included rounds sum $g[H(p)-J]$ at round starts. On $L$ the expected sum is at most $-a B_s+O(G^{5/2})$. Indeed the strong rates at $u$ are at most $F(\sqrt G)=1+O(\sqrt G)$ for small $G$, intermediate rates at $u$ are below $J$, and the bias costs at most $(7/5)\mathbb E\sum_L g|m|$. On $O$, the integrated remainder in Eq.~\eqref{eq:localrate} is bounded up to a constant by
$(\mathbb E\sum_Og\rho^2)^{1/2}(\mathbb E\sum_Og|m|^2)^{1/2}=O(G^{5/2})$.
It remains to bound the linear term.

At the start of included round $k$ the preceding ordinary taps all returned zero. Since $|\beta|\le r+\rho$, their increments give
\[
 |m|\le |M|+rT_{k-1}
       +O\left(\sum_{j\in O}^{\prime}g_j(\rho_j+|m_{j-1}|+g_j)\right).
\]
The prime selects earlier rounds and $m_{j-1}$ is the individual preceding mean. Even summed through $\tau$, the error has expectation $O(G^{3/2})$ by Eq.~\eqref{eq:pilotcost}, Cauchy--Schwarz and $\sum g_j^2\le G^2$. Multiplying by at most $G$ makes its contribution $O(G^{5/2})$. Equation~\eqref{eq:predictable} bounds the term from $M$ by $G(\mathbb E|M_s|+\mathbb E|M_i|)$ before multiplication by $c$. The expected excess through the triggering round is therefore at most
\[
 cr\,\mathbb E\sum_k s_k T_{k-1}+cG\mathbb E|M_s|-a B_s+O(G^{5/2}).
\]
Set $v=\mathbb E|M_s|$. Since $v^2\le\mathbb E|M_s|^2$, we can charge the energy cost before completing the square,
\begin{equation}
 cGv-aB_s\le cGv-av^2+O(G^{5/2})
 =K_{\rm p}G^2-a\left(v-\frac{cG}{2a}\right)^2+O(G^{5/2}).
 \label{eq:square}
\end{equation}
This step is uniform even when $B_s$ is much smaller than $G^2$.

\pdfbookmark[3]{Remaining energy after a click}{proofclick}\textit{What remains after the first click.}
At each ordinary tap through $\tau$, use its individual preceding mean. The conditional click probability is $\mu g+O(g(\rho+|m|+g))$ by expanding $1-\mathrm e^{-gY_i}$. On exactly one count the new mean differs from $-xz$ by $O(\rho+|m|+g)$. The weights $p_iY_i\mathrm e^{-gY_i}$ normalize smoothly near $(-rz,u,0)$ and the means are bounded elsewhere. Two or more counts have probability $O(g^2)$. Sum over these starts, writing $k(\tau)$ for the triggering round and omitting records with no trigger on the left. This gives
\begin{equation}
 \begin{aligned}
 \mathbb E[{\bf1}_{\tau<\infty}|m_\tau+xz_\tau|]&=O(G^{3/2}),\\
 \mathbb E[{\bf1}_{\tau<\infty}(G-T_{k(\tau)})]
 &\le\mu\,\mathbb E\sum_k s_k(G-T_k)+O(G^{5/2}).
 \end{aligned}
 \label{eq:clicktime}
\end{equation}
Indeed, the summed probability errors have the same $O(G^{3/2})$ bound as the preceding primed sum. In the second line $G-T_k$ is fixed at the start of the round and at most $G$. Enlarging the leading sum to all taps of each included round only increases it.

Conditionally on the record through $\tau$, the terminal posterior mean differs from $m_\tau$ by at most $\sqrt{10G}$ in mean modulus. This follows by summing the conditional second moments of all remaining increments, including those in the triggering round. Conditioning back as in Eq.~\eqref{eq:predictable} bounds the expected sum of deviations at \emph{later} round starts weighted by their energies by $(G-T_{k(\tau)})\sqrt{10G}$. Averaging costs $O(G^{5/2})$ since $\Pr(\tau<\infty)=O(G)$. The first line of Eq.~\eqref{eq:clicktime} costs another $O(G^{5/2})$ after multiplication by $G$. Applying the uniform rate bound near $-xz_\tau$, and using $1+x-J>0$, bounds the expected later excess by
\[
 \mu(1+x-J)\mathbb E\sum_k s_k(G-T_k)+O(G^{5/2}).
\]

\pdfbookmark[3]{The finite-round bound}{proofdepth}\textit{The price of a fixed number of rounds.}
The two sums refer to the same included rounds, through the entire triggering round when there is one. Expanding $S^2$ gives
\[
 2\sum_k s_k T_{k-1}=S^2-\sum_k s_k^2,\qquad
 2\sum_k s_k(G-T_k)=G^2-(G-S)^2-\sum_k s_k^2 .
\]
Both omit ordered pairs of taps in the same round. Adding the excesses to the baseline, at most $JG$ on every path, gives
\begin{equation}
 I\le JG+K_0\big(G^2-\mathbb E\sum_k s_k^2\big)+K_{\rm p}G^2+O(G^{5/2}).
 \label{eq:feedbackcost}
\end{equation}
For at most $n$ rounds pad with zeros. Then $\mathbb E\sum_k s_k^2\ge(\mathbb E S)^2/n$ with $\mathbb E S=G-O(G^2)$ by Eq.~\eqref{eq:pilotcost}, costing at least $K_0/n$ in the coefficient. For unrestricted feedback drop the sum of squares. Counting with uniformly bounded reference ratios eventually has no strong taps, so the left side of Eq.~\eqref{eq:square} vanishes and $K_{\rm p}$ drops out.

The bounds are trivial below the near-optimal range and uniform in depth and tap count. At each sufficiently small $G$ pass to finite groupings and limits as in Sec.~\ref{sec:optical} before taking $G$ to zero. Approximating protocols obey the same round or ratio restriction when imposed.

\pdfbookmark[3]{Binary probes attaining the coefficient}{proofpilot}\textit{Attaining the bound.}
Equality to second order in Eq.~\eqref{eq:square} calls for a bias of nearly constant modulus, directed at one of the three phases. We construct it with a preliminary measurement, the pilot. Use a nominal signal budget $Q=(1-G^2)G$ to allow for the mixers below. Put $d=c/(2a)$ and $n=\lceil Q^{-1/2}\rceil$.

First construct a binary experiment that shifts $m/Q$ by $Ve$ or $-Ue$ up to $O(Q)$, starting from $m=O(Q)$, for fixed $U,V>0$ and $|e|=1$. Set $b=U/n$. For $j=0,\ldots,n-1$ count with
\[
 \ell_j=\ln\frac{V+(j+1)b}{V+jb},\qquad
 g_j=Q^2 b^2/\ell_j,\qquad \beta_j=e\ell_j/(Qb).
\]
Stop at the first positive count and retain its index or the all-zero result. Since $\ell_j\ge b/[V+(j+1)b]$, even the all-zero path spends at most
\begin{equation}
 \sum_{j=0}^{n-1} g_j\le Q^2\left[UV+\tfrac12 U^2(1+1/n)\right].
 \label{eq:binarybudget}
\end{equation}

Write $X=\Rea(\bar e\varepsilon)$. The count mean is $\ell_j+2QbX+g_j$. For comparison keep $n,b,\ell_j$ fixed at their current values and remove the signal. Under these reference counts alone the probability to reach $j$ is $V/(V+jb)$ by telescoping. Relative to this law the log likelihood of $j$ preceding zeros is $-2QjbX+O(Q^2)$. A positive count at $j$ adds $2Q(V+jb)X+O(Q^2)$ since the derivative of $\ln(1-\mathrm e^{-y})$ at $\ell_j$ is $(V+jb)/b$. The errors are uniform in $j$ because $\ell_j$ is comparable to $b$, $g_j=O(Q^2 b)$ and the second derivative is $O(b^{-2})$ near $\ell_j$.

The combined log likelihood is therefore $2QVX+O(Q^2)$ for any first positive index and $-2QUX+O(Q^2)$ for all zeros. Since $\langle 2\varepsilon X\rangle_u=e$ and $p=u+O(Q)$, normalization gives the asserted shifts. Their probabilities are $U/(U+V)$ and $V/(U+V)$ up to $O(Q)$. Weighting each tap by its probability of being reached gives the expected energy divided by $Q^2$,
\[
 \sum_j\frac{Vb^2}{(V+jb)\ell_j}+O(Q)=UV+O(1/n+Q),
\]
where $b/[V+(j+1)b]\le\ell_j\le b/(V+jb)$.

Take $(U,V,e)=(d/2,d,1)$. Only after all zeros, which has probability $2/3+O(Q)$, repeat with $(U,V,e)=(\sqrt3d/2,\sqrt3d/2,\mathrm i)$. The resulting mean is $dQz+O(Q^2)$ for one of the three phases $z$. By Eq.~\eqref{eq:binarybudget} the pilot energy $P$ obeys
\begin{equation}
 P\le Q^2d^2\left(\tfrac74+\tfrac1{2n}\right),\qquad
 \mathbb E P=d^2Q^2+O(Q^{5/2}).
 \label{eq:pilotpath}
\end{equation}
The mean coefficient is $d^2/2+(2/3)(3d^2/4)$. The pilot information is $d^2Q^2+O(Q^3)$ since expanding the posterior divergence gives $D(p\Vert u)=|m|^2+O(|m|^3)$.

\textit{Using the remaining signal.}
For sufficiently small $G$, every path has $P<Q$. Count $n$ equal parts of energy $g=(Q-P)/n$ at ratio $-rz$ until the first positive count, then measure the remaining energy $s$ by homodyne detection in direction $\mathrm i z$. Retaining just zero versus positive yields $gH_{-rz}(p)+O(g^2)$ uniformly by expansion since the three intensities are positive and bounded. After $j$ zeros the mean is $z(dQ+rjg)+O(Q^2)$. By the identity after Eq.~\eqref{eq:localrate}, the excess above $Jg$ in this tap is $cg(dQ+rjg)+O(gQ^2+g^2)$. The tap is reached with probability $1-O(Q)$ and clicks with conditional probability $\mu g+O(gQ)$.

Upon a click, $m=-xz+O(Q)$ and $s=(n-1-j)g$. Homodyne then gives $(1+x)s+O(Q^2)$. Indeed its loss from $2s\Var_p X$ for $e=\mathrm i z$ is the divergence of the mixture from the Gaussian centered at the mean in Sec.~\ref{sec:optical}. By $\ln y\le y-1$ and Gaussian integration this is at most $\sum_{i,k}p_i p_k\exp[4s(X_i-\bar X)(X_k-\bar X)]-1=O(s^2)$, with $\bar X=\langle X\rangle_p$. The linear term vanishes by centering.

The baseline $J(Q-P)$ is the same on every continuation. Each of $\sum_j jg^2$ and $\sum_j g(n-1-j)g$ equals $(1-1/n)(Q-P)^2/2$. Also $ng^2=O(Q^{5/2})$. Thus, conditionally on the pilot, the remaining information is
\[
 J(Q-P)+[cd+(1-1/n)K_0]Q^2+O(Q^{5/2}).
\]
Averaging and adding the pilot information gives the coefficient $K_0+cd-ad^2=K_0+K_{\rm p}$, as $1/n=O(\sqrt Q)$.

\pdfbookmark[3]{Signal and reference budgets}{proofbudget}\textit{Signal and reference budgets.}
For each count of nominal signal energy $g_j$ and ratio $\beta_j$, reserve $g_j/(1-G^2)$ of the incident signal and inject a coherent reference of amplitude $\sqrt{g_j}\beta_j/G$ at a mixer of signal power transmission $1-G^2$. The nominal homodyne energy needs no increase. Thus the incident cost is at most $Q/(1-G^2)=G$ on every path, with $G-Q=G^3$. The reference energy is separate. In this implementation the pilot alone uses $\ell_j/G^2$ reference photons on average at tap $j$, totaling $(\ln3)/G^2$ on the all-zero path by telescoping the two stages. This cost describes one construction and gives no lower bound on the absolute reference energy of other receivers.

The construction is asymptotic. At $G=0.02$ even the first stage on its all-zero path would exceed $Q$. Indeed $d>12$ and $\ell_j\le b/(V+jb)$ give $\sum_jg_j\ge Q^2UV=Q^2d^2/2>Q$. The finite-energy comparisons below use other receivers.

\pdfbookmark[3]{Two counting steps in the weak-light limit}{proofsteps}\textit{Two taps already give a positive gain.}
Use the two equal taps of Sec.~\ref{sec:receivers}, each with $g=G(1-G/16)/2$. Switch from $-r$ to $-rw$ after a positive first count and keep both full counts. For either setting, with $u_Y=\langle Y\rangle_p$, the information is
\[
 g\Ent_p Y-\tfrac12 g^2\mathsf d(\langle Y^2\rangle_p,u_Y^2)+O(g^3).
\]
Apply Eqs.~\eqref{eq:two}--\eqref{eq:posterior} to one port of rate $Y$ for time $g$. The rates are bounded above and away from zero, so $\mathcal L$ is smooth on the prior simplex. By time $s$, silence moves the prior by $O(s)$ and a count occurs with probability $O(s)$. Thus $\mathbb E\mathcal L(\pi_s)=\mathcal L(p)+O(s)$ uniformly, giving the expansion.

At the uniform prior $u$ the penalty coefficient is $\mathsf d(\mu^2+2r^2,\mu^2)/2\le r^4/\mu^2<1$ by integrating $\ln(1+y)\le y$. The second prior after zero has mean $rg+O(g^2)$, raising its rate by $crg+O(g^2)$, with $cr\ge r^3/\mu>2.7$. After one count the limiting increase is $cx/2-\mu h(x^2)>0$ since $h(x^2)\le x^4/[2(1-x^2)]<x^3/2$. Multiple counts on the first half affect the second information only at $O(g^3)$. Thus the two penalties at the uniform prior, with changes of order $O(g^3)$ on average, leave a gain over $JG$ of at least $(0.7/4-J/16)G^2-O(G^3)$.

\end{proof}

\subsection{An upper bound at finite energy}\label{sec:finitefb}

\begin{proposition}[finite-energy bounds]\label{prop:finitefb}
For the same three equiprobable phases in one mode and every $G>0$,
\begin{equation}
 \frac{I_{\rm fb}}G\leq
 \min\left\{J+\tfrac75 B(G),\ \tfrac{16}{15}+B(G)\right\},
 \qquad B(G)=\frac23\sqrt G+\frac{G}{2\sqrt2}+\frac{2G^{3/2}}{5\sqrt2}.
 \label{eq:threefb}
\end{equation}
In particular, $I_{\rm fb}/G<1.16882$ at $G=0.02$.
\end{proposition}

\begin{proof}
\textit{Two bounds for one step.}
In Eq.~\eqref{eq:commonrate} put $m_p=\langle\varepsilon\rangle_p$, $y=\Rea(\mathrm e^{-\mathrm i u} m_p)$ and $K=a_1+\sum_{k\ge2,\,3\nmid k}f_k$. Every nonmultiple of three contributes a cosine of mean at most $|m_p|$, while the first has mean $y$. Thus
\begin{equation}
 \Ent_pY\le \Phi(\beta,0)+(K-a_1)|m_p|+a_1 y-\mu h(2xy)
 \le\Phi(\beta,0)+\tfrac75|m_p| .\label{eq:biased}
\end{equation}
Indeed $K-a_1\le f_2+f_4+f_5+t^4/10+t^5/15=1-t^2/6+t^3/10\le1$ by the tail bound. The inequality $\ln(1+s)\le s-3s^2/[2(3+2s)]$ follows since the difference has derivative $s^3/[(1+s)(3+2s)^2]$. Thus $a_1\le t(3-t^2)/(3+2t^2)$ and $K\le U(t)=1+t-t^2/6+t^3/10-3t^3/(3+2t^2)$. For $P=30(3+2t^2)[7/5-U(t)]$, $P''\ge78$ on $[0,1]$, $P(2/3)=20/27$ and $P'(2/3)=-110/27$, giving $P\ge20/27-(110/27)^2/156>0$.

\pdfbookmark[3]{A sharper one-step bound}{proofharmonic}\textit{Keeping the first harmonic.}
For $y\le0$ the first harmonic minus its penalty is nonpositive. For $y>0$ use $h(2xy)\ge2x^2y^2$. Maximizing this quadratic bound gives, with $v=|m_p|$ and $M=1-t^2/6+t^3/10$,
\begin{equation}
 \Ent_pY\le F(t)+(1+t^2)a_1^2/8+Mv\le1.0655+0.9848v<16/15+v .\label{eq:line}
\end{equation}
With $s=t^2$, the bound on $a_1$ above gives $(1+s)a_1^2\le s-s^2+0.4s^3$, since $(3+5s)/(3+2s)^2\le0.4$. Retaining two brackets of $F$ and expanding $(1+s)\ln(1+s)$ through degree five with alternating remainder yields
\[
 F(t)+(1+s)a_1^2/8\le P(t)-t^6(17/210-t/36-t^2/20),
 \quad P(t)=1+t/3-3t^2/8-t^3/6+13t^4/120 .
\]
The parenthesis is positive and exceeds $1/20$ through $t=1/2$. It suffices to check $v=0,1$. For $t\ge1/2$, $P$ and $P+M$ decrease. On $[0,1/2]$ subtract $t^6/20$ from both polynomials. Their second derivatives are below $-0.18$, so each is bounded above by its value plus its squared slope divided by $0.36$ at any trial point. Using $0.38$ for $P$ and $0.30$ for $P+M$ gives upper bounds of $1.0655$ and $2.0503$, respectively, which also cover the original values at $1/2$. This proves Eq.~\eqref{eq:line}. Reciprocal scaling handles radii below one in both rate bounds.

\textit{From one step to a record.}
Tap energy $g_j=G|u_j|^2$ and preceding posterior mean $m_{j-1}$ are known from the past. Both rate bounds extend to homodyne by Sec.~\ref{sec:optical}. The chain rule and path budget give
\begin{equation}
 I(\varepsilon;\mathsf H)\le GJ+\tfrac75\left\langle\sum_j g_j |m_{j-1}|\right\rangle .\label{eq:biascost}
\end{equation}
The other bound replaces $J,7/5$ by $16/15,1$.

\pdfbookmark[3]{The stopped record and its bias}{proofrecord}\textit{How much can earlier detections tell us?}
For $R_j=\sum_{i\le j}g_i$, $R_0=0$ and $0\le s\le G$, stop just before the first step with $R_j>s$, or at completion. Include the length and completion flag in the record $\mathsf H(s)$. The events $R_{j-1}\le s<R_j$ are disjoint and each is known before step $j$. On that event the stopped posterior mean equals $m_{j-1}$. Integrating in $s$, including the nonnegative contribution after completion, gives
\begin{equation}
 \left\langle\sum_j g_j |m_{j-1}|\right\rangle
 \leq \int_0^G \left\langle\left|\langle\varepsilon\mid \mathsf H(s)\rangle\right|\right\rangle\,\dd s .
 \label{eq:stopbudget}
\end{equation}
No conditioning on full expenditure is needed. Include independent random settings in the initial record.

\textit{A stopped measurement.}
For later use allow any complex letters $\ket{\sqrt s\,v_i}$. Their Gram matrix $K_s$ has entries $\exp[s(v_i^* v_k-(|v_i|^2+|v_k|^2)/2)]$, multiplicative in energy. At a fixed history put $\alpha_i=u_j\sqrt G\,v_i$. The outcome amplitudes satisfy
\begin{equation}
 \int V_y(i)^*V_y(k)\dd y=K_{g_j}(i,k).\label{eq:stepgram}
\end{equation}
For counting use $V_n(i)=\exp[-\mathrm i\operatorname{Im}(\gamma^*\alpha_i)-|\gamma+\alpha_i|^2/2](\gamma+\alpha_i)^n/\sqrt{n!}$ and sum the exponential series. For homodyne write $\mathrm e^{-\mathrm i\theta}\alpha_i=a_i+\mathrm i b_i$ and use $V_y(i)=(2/\pi)^{1/4}\exp[-(y-a_i)^2+\mathrm i b_i(2y-a_i)]$. Squared moduli give the required laws and the Gaussian integral gives $\exp[-|\alpha_i-\alpha_k|^2/2+\mathrm i(a_i b_k-b_i a_k)]$.

A stopped history $h$ with amplitude product $V_h$ and expenditure $R(h)\le s$ gives the positive matrix with entries $V_h(i)^*V_h(k)K_{s-R(h)}(i,k)$ and diagonal equal to the likelihoods. Integrating back up the tree restores $K_s$ by Eq.~\eqref{eq:stepgram}, even for unequal branch lengths. Each event therefore defines a positive form dominated by the input Gram matrix, respecting linear relations even at $s=0$. The forms agree on common subcollections and extend by continuity to effects on the closed span. Countable additivity extends as well since the variation of any matrix element between $f,g$ is at most $\|f\|\|g\|$ by positivity. Now specialize to the trine.

Use Eq.~\eqref{eq:residues}, abbreviating $\psi_r(s)$ by $\psi_r$. For an event $A$ of the stopped record with measurement effect $M(A)$, averaging the three phases gives
\[
 \langle\varepsilon\,{\bf1}_{\mathsf H(s)\in A}\rangle
   =\sum_{r=0}^2\bra{\psi_{r+1}}M(A)\ket{\psi_r}
\]
with cyclic indices. Sum absolute values over a finite partition. Positivity, Cauchy--Schwarz and completeness bound the sum by $\sum_r\sqrt{p_r(s)p_{r+1}(s)}$. Shrinking angular bins of the posterior mean attain the mean of its modulus in the limit. The series gives $p_0\le1$, $p_1\le s$, $p_2\le s^2/2$, so
\begin{equation}
 \left\langle\left|\langle\varepsilon\mid \mathsf H(s)\rangle\right|\right\rangle
 \leq \sqrt{s}+\frac{s}{\sqrt2}+\frac{s^{3/2}}{\sqrt2}.
 \label{eq:postroot}
\end{equation}

Integration gives $GB(G)$ and hence Eq.~\eqref{eq:threefb} by Eqs.~\eqref{eq:biascost} and \eqref{eq:stopbudget}. At $G=0.02$ the second bound is $4003/3750+43\sqrt2/600$. Finite grouping extends the result to the allowed limits.
\end{proof}

\pdfbookmark[3]{A quantum lower bound}{proofinterval}\textit{A quantum lower bound.}
For $0<G\le1/16$ put $x=\sqrt G$, $z=x/\sqrt2$, $Y=|-r_*+\varepsilon|^2$ and $\beta=-r_*(1+z)$. The bracket on $t_*$ gives $|\beta|x<1$. Equation~\eqref{eq:probe}, relative entropy against the law weighted by $Y$, and stationarity before Eq.~\eqref{eq:derivative} give
\begin{align}
 \mathrm e^G I_*/G&\ge\langle|\beta+\varepsilon+z\varepsilon^2|^2\ln(Y/\langle Y\rangle)\rangle=J+C_3x+JG/2,\nonumber\\
 I_*/G&\ge J+xT(x),\qquad T(x)=1.1351(1-x^2)-0.5262x-0.0211x^3+0.544x^4>0.93 .\label{eq:probeall}
\end{align}
Use $\mathrm e^{-G}\ge1-G+0.48G^2$ and the bounds in Sec.~\ref{sec:correction}. For polynomial checks on $[l,r]$ substitute $x=(l+rv)/(1+v)$ and clear denominators. For $T-0.93$ on $[0,1/4]$ all coefficients are positive.

\subsection{The optimal fixed interferometer}\label{sec:fixed}

Two counts can carry some of the same information about the phase. We compute this redundancy for a balanced network, then show why redistributing the signal cannot improve the optimum.

\begin{proposition}[fixed optics]\label{prop:fixed}
For all sufficiently small $G>0$, a fixed network attaining $I_{\rm fix}$ has three observed amplitudes
\begin{equation}
 \sqrt{G/3}\,(\varepsilon-r_G w^j),\qquad j=0,1,2,\qquad r_G=r_*+O(G).
 \label{eq:tritter}
\end{equation}
It records all photon numbers. For $r$ near $r_*$ put $\mu=1+r^2$, $x=r/\mu$, $h(v)=(1-v)\ln(1-v)+v$ and define
\begin{equation}
 A(r)=\mu^2 h(-2x^2),\qquad B(r)=\mu^2 h(x^2),\qquad
 K(r)=-\frac{A(r)+2B(r)}6 .
 \label{eq:pairs}
\end{equation}
Then $I_{\rm fix}=JG+K_{\rm fix}G^2+O(G^3)$ with $K_{\rm fix}=K(r_*)$. The constant radius $r_*$ already attains both terms. At least three distinct settings carrying signal are necessary for a deterministic finite counting design to attain both.
\end{proposition}

\begin{proof}
\textit{Counting all photons.}
The signal column $(1,1,1)/\sqrt3$ and reference column $-(1,w,w^2)/\sqrt3$ are orthonormal. Complete with one vacuum input and use a coherent reference of mean photon number $r^2G$. With radius $r$ the total count is Poisson of mean $\mu G$, independent of the word. Given the word $w^k$ and total $n$, the ordered port labels are independent draws with probabilities $(1-2x)/3$ at $k$ and $(1+x)/3$ elsewhere. Random ordering given the counts reveals no further information. Write $H_n(r)$ for the mutual information of these $n$ labels with the word. The exact information divided by $G$ is
\begin{equation}
 P(G,r)=\mathrm e^{-\mu G}\sum_{n\ge1}\frac{\mu^nG^{n-1}}{n!}H_n(r)
 = f(r)+G K(r)+O(G^2),
 \label{eq:whole}
\end{equation}
where $f(r)=\Phi(-r,0)$.
Indeed $\mu H_1=f$. The two labels are independent given the input, so $2H_1-H_2$ is their mutual information. Relative to independent uniform labels their joint law has likelihood ratios $1+2x^2$ on equal labels and $1-x^2$ otherwise. This gives $K$ in Eq.~\eqref{eq:pairs}. In particular $A>B>0$, since $h(-2v)\ge2v^2/(1+2v)>v^2/[2(1-v)]\ge h(v)$ for $0<v=x^2\le1/4$, by integrating $h''$ twice.

The series is smooth up to $G=0$ locally in $r$. All single-label probabilities stay bounded away from zero, so log likelihoods and their derivatives of any fixed order grow at most polynomially in $n$ (differentiate the products and their positive average). The factorial controls these powers. Since $f''(r_*)<0$ by Sec.~\ref{sec:readout}, $P$ has a unique stationary radius $r_G$ in a small interval about $r_*$ for small $G$. Its radial derivative decreases there and changes sign across the interval. Expanding this derivative gives $r_G=r_*+O(G)$.

\textit{A comparison that allows arbitrarily many ports.}
Relax the optical constraints to finite lists of independent counts conditional on the word, with means $G t_i Y_{\beta_i}$ where $Y_\beta=|\beta+\varepsilon|^2$, $t_i>0$, $\sum_i t_i\le1$. Indeed $t_i$ is the squared modulus of the signal-column entry and $\beta_i$ absorbs its phase. Pure reference outputs can be ignored. The relaxation need not enforce orthogonality with the reference. The candidate~\eqref{eq:tritter} meets that constraint exactly.

Write $\nu=\sum_i t_i\delta_{\beta_i}$ and $P_\nu=I(\nu)/G$. Identical settings can be merged since the split of their sum is independent of the input. For a prior $p$ let
\[
 H_\beta(p)=\Ent_pY_\beta,\quad q_\beta=\langle Y_\beta\rangle_p,\quad
 L_{\beta\gamma}(p)=\mathsf d(\langle Y_\beta Y_\gamma\rangle_p,q_\beta q_\gamma).
\]
Let $u$ be the uniform prior. For the posterior $p$ of any such record,
$\mathbb E p=u$ and $\mathbb E\|p-u\|^2\le2I(\nu)\le2GJ$.
Indeed $D(p\|u)=\sum_i\mathsf d(p_i,1/3)\ge\|p-u\|^2/2$ by the curvature $1/y\ge1$ for $0<y\le1$ and continuity.

Take disjoint small closed disks about $-r_* w^j$ on which $Y_\beta$ is positive and the real Hessian of $H_\beta(u)$ in $\beta$ is uniformly negative definite, using the quadratic loss in Sec.~\ref{sec:readout}. On the disks $H,L$ and all needed derivatives are bounded uniformly over priors. Along any segment $\nu_s=\nu_0+s\sigma$ of designs supported there, with posterior $p_s$,
\begin{equation}
 \frac{\dd P_{\nu_s}}{\dd s}=\int \mathbb E H_\beta(p_s)\,\dd\sigma(\beta),\qquad
 \frac{\dd^2 P_{\nu_s}}{\dd s^2}=-G\iint\mathbb E L_{\beta\gamma}(p_s)\,\dd\sigma(\beta)\dd\sigma(\gamma).
 \label{eq:tagged}
\end{equation}
To see this, vary just the mass at $\gamma$ in Eq.~\eqref{eq:posterior}. The derivative of the joint weight is $G Y_\gamma(w_{N-e_\gamma}-w_N)$. Apply the bracket there first to $\sum_i p_i\ln p_i$, then to $q_\beta\ln q_\beta$. It gives $H_\gamma$ and $L_{\beta\gamma}$ respectively after removing $G|w_N|_1$. The linear part of $H_\beta$ has constant expectation. Sum with the signed mass changes on the union of the supports. On the open segment the same factorial bounds justify differentiation, and continuity gives the one-sided formulas at the endpoints, including zero masses.

\textit{Discarding inefficient settings in the upper bound.}
Outside the disks $H_\beta(u)\le J-\delta$ for some $\delta>0$, since the limit at infinity is $1<J$. Denote the total outside and unused signal fraction by $b$. Dropping the outside counts costs at most $Gb(J-\delta)$ by conditional independence given the word and the single-port bound. This applies even to dark outputs and arbitrarily bright references. Replace the missing fraction by $b\eta$, where $\eta$ assigns mass $1/3$ to each $a_j=-r_G w^j$. By the first derivative in Eq.~\eqref{eq:tagged} the added information is $Gb[J+O(G)]$, uniformly. Taylor expansion of $H_{a_j}(p)$ at $u$ has zero mean linear term and mean remainder $O(G)$. The replacement thus gains at least $Gb\delta/2$ for small $G$.

\textit{Balancing the three directions.}
It remains to compare a unit mass design $\nu$ on the disks to $\eta$. Write $s_j$ for its masses on the disks and $a(\beta)=a_j$ in disk $j$. Set
\[
 V=\int|\beta-a(\beta)|^2\,\dd\nu,\qquad M^2=\sum_{j=0}^2(s_j-1/3)^2 .
\]
Use Eq.~\eqref{eq:tagged} from $\eta$ towards $\nu$, with $\sigma=\nu-\eta$. At $\eta$ the function $U(\beta)=\mathbb E H_\beta(p_0)$ has equal values at all $a_j$ by rotation and zero tangential derivative there by reflection. The common radial derivative is $\partial_r P(G,r_G)=0$. Indeed move all three radii by $d$ and integrate the first formula in Eq.~\eqref{eq:tagged} along the segment between the two designs. After division by $d$ the integrand is the mean of three radial difference quotients. The posterior law tends to that at $\eta$ as $d\to0$ for each point of the segment, since the limiting split labels are uninformative given the merged counts. Bounded derivatives and the uniform Poisson tail justify the limit. The Hessian of $U$ remains uniformly negative definite by the posterior estimate and smoothness. Thus $\int U\,\dd\sigma\le-cV$ for some $c>0$.

In the second derivative split the signed measure as
\[
 \sigma=\sum_j(s_j-1/3)\delta_{a_j}+\int(\delta_\beta-\delta_{a(\beta)})\,\dd\nu(\beta).
\]
On the three centers the matrix of $\mathbb E L(p_s)$ has entries $A(r_*)+O(G)$ on the diagonal and $B(r_*)+O(G)$ off it. Indeed at $u$ the covariances of the intensities are $2r_G^2$ and $-r_G^2$ respectively, and Taylor expansion in the posterior costs $O(G)$ as above. Thus the first part paired with itself contributes at least $(A-B)M^2/2$ to the double integral for small $G$, with $A,B$ evaluated at $r_*$. The cross terms are $O(M\sqrt V)$ by bounded first derivatives. Pairing the differences costs $O(V)$ by bounded mixed derivatives and $(\int|\beta-a(\beta)|\,\dd\nu)^2\le V$. Completing the square leaves a lower bound $c_1M^2-c_2 V$ for positive constants independent of the design. Integrating with weight $1-s$ and taking $G$ small gives
\begin{equation}
 P_\eta-P_\nu\ge cV/2+c_1GM^2/2 .
 \label{eq:stability}
\end{equation}
Together with the gain from replacing inefficient settings, this bound proves optimality. No constant depends on the number, strengths or original ratios of the ports. Random settings can be revealed, and processing and the finite-grouping limits in Sec.~\ref{sec:optical} preserve the upper bound.

A deterministic finite family within $o(G^2)$ of the optimum must therefore have $b=o(G)$ and, after replacement, $V=o(G)$ and $s_j\to1/3$. Each disk must contain an original signal port.
\end{proof}

Substituting the bracket of Sec.~\ref{sec:readout} into Eq.~\eqref{eq:pairs} gives $-0.40580<K_{\rm fix}<-0.40578$. The argument supplies no numerical threshold for global optimality. The bounds below use the three ports as an achievable design at every energy.

\subsection{An optimal unrestricted measurement at positive energy}\label{sec:qopt}

Normalize the residue vectors in Eq.~\eqref{eq:residues} to $\ket{e_j}=\ket{\psi_j(G)}/\sqrt{p_j}$, $p_j=p_j(G)$. In this basis the signal has coordinates $(\sqrt{p_0},\sqrt{p_1}\varepsilon,\sqrt{p_2}\varepsilon^2)$. Write $z=\sqrt{p_2/p_1}$ and $\theta=z/(1+z)^2$.

\begin{proposition}[unrestricted measurements]\label{prop:qopt}
For $0<G\le1/50$ define
\[
 X(y)=\ln(3-2\mathrm e^y),\quad s(y)=-[X(y)+2y]/3,\qquad
 D(y)=2y+y^2/s(y).
\]
Then
\begin{equation}
 I_*=p_1(1+z)^2\max_{0.172\le y\le 0.25}\{D(y)-2\theta y\}.
 \label{eq:qopt}
\end{equation}
For a maximizing $y_0$, set $\beta=-(1+z)(1+y_0/s(y_0))$. Use the three effects in Eq.~\eqref{eq:probe} with $\ket j$ replaced by $\ket{e_j}$, $\sqrt G$ by $\sqrt{p_1/p_0}$ and $\chi=0$. Complete by a fourth effect. This measurement attains the maximum.
\end{proposition}

\begin{proof}
\textit{Entropy as a quadratic form.}
For uniform averaging, $\Ent V=\sup\langle V\ell\rangle$ over real triples with $\langle\mathrm e^\ell\rangle=1$, by nonnegative relative entropy and limits at zeros of $V\ge0$. Take $\ell=(X(y),y,y)$ with $0\ne y<\ln(3/2)$. In the orthonormal basis $1,\varepsilon,\varepsilon^2$, multiplication by $\ell$ has diagonal $-s$ and off-diagonal $-s-y$, with $s>0$ by strict log concavity. For $V=|A+B\varepsilon+C\varepsilon^2|^2$, maximizing $\langle V\ell\rangle$ over $A$ gives $A=-(1+y/s)(B+C)$ and value
\begin{equation}
 D(y)(|B|^2+|C|^2)+2[D(y)-y]\Rea(B^* C). \label{eq:qform}
\end{equation}
Taking $(B,C)=(1,0)$ gives $D(y)\le J$. At $(1,z)$ this gives the objective in Eq.~\eqref{eq:qopt} before multiplication by $p_1$.

Termwise comparison gives $0<z\le\sqrt{G/2}\le 0.1$, so $0<\theta<0.083$. Direct bounds give $D(0.172)>1.045$, $D'(0.172)>0.166$ and $D'(0.25)<0$. These follow by summing the exponential through degree 12 with tail at most $2(0.25)^{13}/13!$, and using the logarithm bound in Sec.~\ref{sec:readout} with 40 terms. Hence every maximizer $y_0$ is interior. The proposed effects are feasible since $|\beta|\le1.1(J/0.172-1)<5.64$ and $p_1/p_0\le G$. Cyclic averaging their information and using Eq.~\eqref{eq:qform} gives the lower bound.

\textit{The dual bound.} Write $D_0=D(y_0)$ and put
\[
 a=D_0+(D_0-y_0)z,\qquad b=D_0+(D_0-y_0)/z,\qquad
 T=a+b,\qquad P=ab .
\]
We prove $\Ent V\le a|B|^2+b|C|^2$ for all complex $A,B,C$. Summing over refined outcomes gives $I_*\le ap_1+bp_2$, exactly the lower bound. The reduction applies to arbitrary outcome spaces by finite grouping as in Sec.~\ref{sec:signals}.

We will use $T>9.9$ and $1<P/T<1.053$. Indeed $D_0\ge1.045+2\theta(y_0-0.172)$ by the trial value $0.172$, while $D_0\le J<1.053$. Thus $T=(D_0-y_0)/\theta+2y_0>0.795/0.083+0.344>9.9$ and $P=D_0 T-2D_0 y_0+y_0^2$. In particular
\[
 \theta(P-T)=(D_0-1)(D_0-y_0)-\theta(2y_0-y_0^2)>0
\]
since $2y-y^2-1.59(y-0.172)<0.317$ on the interval and $0.045\cdot0.795>0.083\cdot0.317$.

Transfer $\operatorname{diag}(0,a,b)$ to the word basis by the unitary Fourier matrix, and subtract $\operatorname{diag}(\ell_1,\ell_2,\ell_3)$. Its diagonal entries are $T/3-\ell_i>0$. All principal minors of order two are bounded below by $P/3-2(T/3)\ln(3/2)+\ln^2(3/2)>0$, since $\ln(T/3-\ln v)$ is convex and decreasing for $0<v\le3$ and any pair has average exponential at most $3/2$. It remains to bound the determinant
\[
 -\ell_1\ell_2\ell_3+(T/3)\textstyle\sum_{i<j}\ell_i\ell_j
                 -(P/3)\textstyle\sum_i\ell_i .
\]
It tends to infinity when the least entry tends to $-\infty$. Indeed first clip all entries below $-2$ to $-2$. Then lower them one by one to their prescribed values. Each pair throughout has average exponential at most $(3+2\mathrm e^{-2})/2<\mathrm e^{1/2}$, so each minor is at least $(P-T)/3+1/4$. The determinant starts bounded on the clipped box and grows at least linearly with the total decrement.

At a constrained minimum two entries must coincide. Otherwise order them $u<v<w$. Subtracting the stationary equations for successive entries gives
\[
 (T/3-w)/[u,v]=(T/3-u)/[v,w],
 \qquad T/3=w+[u,v]/[u,v,w],
\]
Here brackets denote divided differences of the exponential. Two integrations give $[u,v,w]$ as the integral of $\exp(au+bv+(1-a-b)w)$ over $a,b\ge0$, $a+b\le1$. Put $a=rt$, $b=r(1-t)$. Since $w\ge u,v$, the integral is at least $\int_0^1r\,\dd r\int_0^1\mathrm e^{tu+(1-t)v}\dd t=[u,v]/2$. Thus $T/3\le\ln3+2$, a contradiction.

\textit{Two equal entries.} Write these entries as $y$ and the third as $X(y)$. The determinant equals
\[
 \frac{d(y)}3 H(y),\qquad
 d(y)=P-2Ty+3y^2>0,\qquad
 H(y)=\frac{y(Ty-2P)}{d(y)}-X(y).
\]
Here $d/3$ is the minor of the equal pair. We have $H(0)=0$ and $H(y_0)=H'(y_0)=0$. To see the latter identities, eliminate $A$ in the Fourier basis as in Eq.~\eqref{eq:qform}. The remaining difference at $y_0$ is $(D_0-y_0)|\sqrt z B-C/\sqrt z|^2$. On its null vector $(1,z)$ the derivative vanishes by stationarity of the objective. In a basis starting with this vector the derivative of the determinant therefore vanishes as well.

The sign of $H'(y)$ is that of
\[
 M(y)\mathrm e^y-N(y),\qquad
 M=P^2-2PTy+2T^2y^2-4Ty^3+3y^4,\quad
 N=P^2-PTy+(T^2-3P)y^2 ,
\]
by differentiation. For $u=-y>0$, $N(-u)\mathrm e^u-M(-u)>0$ by expansion. The coefficients of degrees one through four are
\[
 P^2-PT,\quad P^2/2+PT-3P-T^2,\quad
 P^2/6+PT/2-3P+T^2-4T,\quad P^2/24+PT/6-3P/2+T^2/2-3 ,
\]
all positive, as are the higher ones. For $y>0$ the constant coefficient of $M\mathrm e^y-N$ is zero, the linear one is $P(P-T)>0$, and every coefficient of degree $k\ge3$ is positive. Multiplying the latter by $(k-1)!/T^2$ gives
\[
 \frac{(P/T)^2}{k}-2P/T+(k-1)
 \left[2-\frac{4(k-2)}T+\frac{3(k-2)(k-3)}{T^2}\right].
\]
For $3\le k\le5$ drop the last positive or zero term in brackets. For $k\ge6$ the bracket is at least $2-(4+3/T)^2/12>0.45$.

Thus $(M\mathrm e^y-N)/y$ is strictly convex on the positive half-line and starts positive. The function $H$ decreases to zero on the negative side and increases immediately to the right of zero. Its stationary zero $y_0>0$ must be the second of at most two positive stationary points. Hence $H\ge0$ everywhere on the required domain. This proves the dual bound and the proposition.
\end{proof}

For a single dual valid at all energies set $y_0=0.173$, $\theta=D'(y_0)/2$, $z=2\theta/(1-2\theta+\sqrt{1-4\theta})$. The same series give $0<\theta<0.083$, $0.09979<z<0.0998$ and $1.0452<D_0<1.04536$. Hence $D_0>1.045+2\theta(y_0-0.172)$ at this stationary point as required above. For all $G>0$,
\begin{equation}
 I_*\le ap_1(G)+bp_2(G),\qquad a<1.13243,\quad b<9.788 .
 \label{eq:qpoint}
\end{equation}
Here $z$ sets the dual coefficients. It need not equal the amplitude ratio of the signal being bounded.

\subsection{An explicit weak-light bound for every feedback protocol}\label{sec:score}

To build the order-$\sqrt s$ bias allowed by Eq.~\eqref{eq:postroot} at small $s$, a receiver needs large reference-to-signal amplitude ratios or homodyne detection. We track the cost under vacuum with the same adaptive settings.

\textit{A price for large references.}
For a count with reference ratio of modulus $r$ put $t=1/r$, with $t=\infty$ at zero reference and $t=0$ for homodyne. Set
\[
 c_0=1.27,\qquad d_0=0.05236,\qquad t_0=0.31,\qquad
 a=(1-t/t_0)_+ .
\]
For every prior with mean $m$ the rate bound of Sec.~\ref{sec:threefeedback} satisfies
\begin{equation}
 H(p)\le J+c_0|m|-d_0 a^2 . \label{eq:price}
\end{equation}
In fact for $0\le t\le1$ the first harmonic estimate of Sec.~\ref{sec:finitefb} gives, for any $c\ge1$,
\[
 H(p)\le F(t)+c|m|+(1+t^2)(U(t)-c)_+^2/8 .
\]
Here $U(t)$ is the upper bound on $K$ from Sec.~\ref{sec:finitefb}. For $y\le0$ in that estimate use $K-a_1\le1$. For $y>0$, use $|m|\ge y$ and complete the square in $(K-c)y-2y^2/(1+t^2)$. The reciprocal-radius scaling handles $t>1$.

On $[0,0.3111]$, $U\le c_0$. Up to $t_0$ we have
\[
 F(t)\le P(t)=1+t/3-t^2/2-t^3/6+7t^4/30-11t^6/84
              +t^7/36+t^8/20-t^9/45+t^{10}/66 ,
\]
by retaining three brackets of the series of Sec.~\ref{sec:readout} and using the alternating expansion of $(1+t^2)\ln(1+t^2)$. On this interval $P+d_0(1-t/t_0)^2<J$. Indeed the root bracket and log bounds in Sec.~\ref{sec:correction} give $J>J_c=1.0523685$. Substitute $t=bv/(1+v)$ in $(3+2t^2)(c_0-U)$ with $b=0.3111$ and in $J_c-P-d_0(1-t/t_0)^2$ with $b=t_0$. After multiplication by $(1+v)^5$ and $(1+v)^{10}$, respectively, all coefficients are strictly positive.

On $[0.3111,1/2]$, $U-c_0\le t-0.3111$ by differentiation. Section~\ref{sec:readout} gives $F''\le-0.48$ from $t_*$ to $1/2$. Thus $J-F(t)\ge0.24(t-t_*)^2$ absorbs the square. On $[1/2,1]$ use $F(t)\le F(1/2)<1.036$ and $U\le7/5$. This proves Eq.~\eqref{eq:price}, including the limiting cases.

\textit{A vacuum derivative.}
Use the stopped record of Eq.~\eqref{eq:stopbudget}. If needed pad a branch with a zero-reference tap to spend all $G$. Its count is independent of the word given the history. Complete settings on null branches subject to the same path budget. Let $a_s$ be the price factor $a$ of the tap covering energy coordinate $s$ and let $\mathbb E_0$ refer to vacuum in the signal input, retaining the same settings as functions of the record. Put
\[
 B_0=\int_0^G\mathrm e^{-s}\mathbb E_0 a_s^2\,\dd s .
\]
For a completed count with $g_j>0$ and $\beta_j\ne0$ define
$Z_j=(N_j-g_j|\beta_j|^2)/\overline{\beta_j}$.
For a quadrature of mean $\sqrt{g_j}\Rea(\bar e_j\varepsilon)$ and variance $1/4$, put $Z_j=2\sqrt{g_j}e_j Y_j$ for the measured value $Y_j$. Otherwise put $Z_j=0$. Write $Z(s)$ for the sum over completed taps.

For the effects $M$ of the stopped measurement,
\begin{equation}
 \sqrt s\,\bra1 M(\dd h)\ket0=Z(s)\,\mathbb P_0(\dd h).
 \label{eq:vacscore}
\end{equation}
The span in Eq.~\eqref{eq:stepgram} contains the vacuum and, by differentiation in the closure for $s>0$, the one-photon vector. Differentiate the record probability at zero with respect to $\bar v$, meaning half the real derivative plus $\mathrm i/2$ times the imaginary derivative. The coherent-state expansion gives the left side. The product of conditional laws with means $g_j|\beta_j+v|^2$ or $\sqrt{g_j}\Rea(\bar e_j v)$ gives the right side. Zero-reference counts of positive multiplicity have zero first derivative as well as zero vacuum probability. To justify differentiation for continuous records, the vector expansion has norm remainder $O_s(|v|^2)$. The corresponding probability remainder has the same order in total variation since the variation of $\bra f M\ket g$ is at most $\|f\|\|g\|$ by positivity. Thus the real difference quotients converge in $L^1$ of the common history measure, and a pointwise convergent subsequence identifies each limit with the product derivative. No uniform displacement bound is required.

Let $b_s$ be the mean posterior modulus under the true prior. Keeping the vacuum to one-photon term in the proof of Eq.~\eqref{eq:postroot} gives
\begin{align}
 b_s &\le \mathrm e^{-s}\mathbb E_0 |Z(s)|+(s+s^{3/2})/\sqrt2+3s^2/\sqrt{24},\nonumber\\
 \mathbb E a_s^2 &\ge \mathrm e^{-s}\mathbb E_0 a_s^2-s^{3/2}/\sqrt6 . \label{eq:sectorcost}
\end{align}
In fact the tails after the first vectors in residues zero and one have norms at most $s^{3/2}/\sqrt6$ and $s^2/\sqrt{24}$ by the factorial series. Their contributions to the first matrix measure are bounded by $s^2/\sqrt6+s^2/\sqrt{24}$, using $\|\psi_1(s)\|\le\sqrt s$. The two other cyclic terms cost at most $s/\sqrt2+s^{3/2}/\sqrt2$. For the second line retain just residue zero in the phase average of the effect weighted by $a_s^2$. Its off-diagonal element between orthogonal unit vectors has modulus at most $1/2$, by subtracting half the identity.

\textit{Spending the signal.}
Under vacuum the $Z_j$ are conditionally centered with conditional second moments at most $g_j$. For counts their conditional mean moduli are at most $2r_jg_j$. Thus $\mathbb E_0|Z(s)|\le\sqrt s$ by orthogonality. Alternatively split each increment as $(1-a_j)Z_j+a_jZ_j$. The first parts have total mean modulus at most $2s/t_0$, since $(1-a_j)r_j\le1/t_0$ for counts and the homodyne part vanishes. The sum of the second parts has second moment at most
$\mathbb E_0\int_0^s a_u^2\dd u\le\mathrm e^s B_0$.
The weights and completion indicators are fixed before the corresponding outcome.

Write $x=\sqrt G$. Use the first estimate up to $s=hG$ and the split estimate thereafter, with $0\le h\le1$. Integrate Eqs.~\eqref{eq:price} and \eqref{eq:sectorcost} as in Eq.~\eqref{eq:stopbudget}. Bounding exponentials of nonpositive arguments by one and maximizing $c_0(1-h)G\sqrt{B_0}-d_0 B_0$ gives
\begin{align}
 I_{\rm fb}/G &\le J+\tfrac23 c_0 h^{3/2}x+G W_h(x),\label{eq:scorebound}\\
 W_h(x)&=\frac{c_0(1-h^2)}{t_0}+
 \frac{c_0^2(1-h)^2}{4d_0}+
 c_0\left(\frac1{\sqrt8}+\frac{\sqrt2 x}{5}+\frac{x^2}{\sqrt{24}}\right)
 +\frac{2d_0 x}{5\sqrt6} .\nonumber
\end{align}
This bound is uniform in the number of steps and extends by finite grouping to the allowed limits.

\subsection{A receiver with two possible starting priors}\label{sec:firstclick}

Count until the first click, then measure the imaginary quadrature. With a pilot on part of the interval we obtain
\begin{equation}
 I_{\rm fb}>JG+2G^2\qquad (0<G\le1/16).
 \label{eq:firstclick}
\end{equation}

\textit{Preparing the prior.}
Let $z$ be the probability difference of $w,w^2$ divided by their total. For $u=z^2>0$ use
\[
 \lambda=\frac{3(1-u)}{8u}\left(1+\sqrt{\frac{3-15u}{3+u}}\right),\qquad
 \beta=-\frac{2\lambda(u+\mathrm i\sqrt3 z)}{3(1-u)} .
\]
In the order $1,w,w^2$ the rates $|\varepsilon+\beta|^2$ are $\lambda$ times $1,(1-z)/(1+z),(1+z)/(1-z)$. A click interchanges the probabilities of the pair. Under silence the normalized weights obey $\dot p_i=p_i(\lambda-|\varepsilon_i+\beta|^2)$ in signal time $s$, so the pair mass stays fixed and $\dot z=2\lambda z$. Thus $u$ grows deterministically. Through $u=0.006$, squaring gives
\[
 \frac{\dd s}{\dd u}=\frac1{4\lambda u}\le \frac13+0.8u=F_0'(u),\qquad F_0(u)=u/3+0.4u^2 .
\]
Split a tied pair to contrast magnitude $1/20$, then the two most probable labels from $1/41$ to $3/41$, keeping both signs. This gives $(p,q/2,q/2)$ with $p=11/30$, $q=1-p$, up to rotation or reflection. The signal used is at most $F_0(1/400)+F_0(9/1681)-F_0(1/1681)<\tau$, where $\tau=2.434\times10^{-3}$. The two signs supply
$D_p=p\ln(3p)+q\ln(3q/2)>D_-=2.461\times10^{-3}$ nats.

For a tie, design for a small positive starting contrast. Rates are then bounded and smooth between counts. On a mesh of width $\delta$, freeze the settings and update the sign by count parity. Under each word the transition error is $O(\delta^2)$ per step, including multiple counts, hence $O(\delta)$ overall. Let mixer loss vanish at fixed depth, refine the mesh, then let the contrast vanish. The total variation error from using the true prior under the same control is at most that of the priors. This suffices for finite groupings (Sec.~\ref{sec:optical}). There is no common reference budget.

\textit{First click.} With signal $T$, count setting $-r$ and loss bounds $c,m$, use
\[
 \begin{array}{c|ccccc}
 & p&r&T&c&m\\ \hline
 \text{no pilot}&1/3&r_*&G&22&19.5\\
 \text{two splits}&11/30&23/8&G-\tau&19.2&15.5
 \end{array}
\]
The second row is for $G\ge1/64$. Discard any surplus pilot allowance. Set
\[
 a=(r-1)^2,\quad b=1+r+r^2,\quad d=pa+qb,\quad k=(a+b)/2,\qquad
 A=p\mathsf d(a,d),\quad B=q\mathsf d(b,d).
\]
With $q=1-p$, $D_{1/3}=0$ and $v=T-s$,
\begin{equation}
 I_{\rm fb}\ge D_p+\int_0^T\!
 \left[A\mathrm e^{-as}+B\mathrm e^{-bs}-cs^2\mathrm e^{-ks}
 +\mathrm e^{-bs}(3qb v/2-mv^2)\right]\dd s .
 \label{eq:twoprior}
\end{equation}
Stop at the first count in a fine subdivision. As mesh and mixer loss vanish, survival is $S=p\mathrm e^{-as}+q\mathrm e^{-bs}$ with click density $D=-S'$ and hazard $d_s=D/S$. Riemann sums suffice since the click probabilities and information have uniform $O(\delta^2)$ errors at first order for these positive bounded rates.

The count information per unit signal, weighted by survival, is $A\mathrm e^{-as}+B\mathrm e^{-bs}-S\mathsf d(d_s,d)$ by subtraction of the comparison divergence. A click leaves probability $z_s=qb\mathrm e^{-bs}/D$ shared equally between the two nonreal phases. The conditional quadrature information is $3z_sv/2$ minus the divergence from the vacuum Gaussian. The likelihood ratio $W$ is at least $\mathrm e^{-3v/2}$ by pairing the opposite shifts. Integrating the second derivative $1/W$ and bounding the reciprocal by its chord gives
\begin{equation}
 W\ln W-W+1\le(W-1)^2(1/3+1/(6W)). \label{eq:chord}
\end{equation}
The coefficient is below $0.517$ and the Gaussian mean square of $W-1$ is $z_s^2[\cosh(3v)-1]\le4.52 z_s^2 v^2$ by completing squares and using the series. Since $z_s\le qb/d$ and $0.517(4.52)(qb)^2/d<m$, the last term in Eq.~\eqref{eq:twoprior} follows.

For the count loss, $d_s'$ is minus the conditional rate variance, so $d_s\ge d-(b-a)^2/64=:d_-$. Use $S\ge2\sqrt{pq}\,\mathrm e^{-ks}$ and $\sinh y/y\le1.016$ for $y=(b-a)s/2\le0.302$. Both hyperbolic estimates follow by summing through degree four and bounding the tail geometrically. Since $S(d-d_s)=pq(b-a)(\mathrm e^{-as}-\mathrm e^{-bs})$, Eq.~\eqref{eq:chord} gives
\[
 \frac{S\mathsf d(d_s,d)}{s^2\mathrm e^{-ks}}\le
 \frac{[1.016\,pq(b-a)^2]^2}{2d\sqrt{pq}}\left(\frac13+\frac d{6d_-}\right)<c .
\]

\textit{Integrating.}
Use the Taylor polynomials of the exponentials of degrees five in the first two terms, two in the loss with coefficient $c$, and three in the last term, whose prefactor is nonnegative. Subtract $D_p+(A+B)T$ and divide by $T^2$. Integrating $s^i(T-s)^j$ as $i!j!T^{i+j+1}/(i+j+1)!$ gives the following coefficientwise lower bounds in ascending powers of $T$,
\[
 (3.35,-36.19,165.9,-543,-89),\qquad
 (2.443,-25.5,98.9,-270,-40).
\]
Here $A+B=J$ in the first row and $A+B>1.1117$ in the second by the log series of Sec.~\ref{sec:readout}. The first polynomial decreases through $1/16$ and exceeds $1.6$ there and $2$ at $1/64$. In the second use $T\le1/16-\tau$ to obtain
\begin{equation}
 I_{\rm fb}>P(G):=D_-+1.1117T+2.443T^2-25.5T^3+82T^4
 \qquad(1/64\le G\le1/16).
 \label{eq:pilotlower}
\end{equation}
With $J_+$ from Sec.~\ref{sec:correction}, the difference $P(G)-G(J_++2G)$ is positive and its second derivative negative at both endpoints. The second derivative is a convex quadratic, so the difference is positive throughout by concavity. This proves Eq.~\eqref{eq:firstclick}.

\subsection{Comparing the three optima}\label{sec:ratio}

\noindent For the single-mode trine, $R$ uses the fixed receiver's deficit as denominator. The other ratios use $I_*$.
\begin{center}
\begin{tabular}{@{}l@{\qquad}l@{\qquad}l@{}}
\hline
\textbf{Signal energy} & \textbf{Bounds} & \textbf{Proof} \\ \hline
$0<G\le 1/16$ & $\tfrac74\sqrt G<R<\min\{11.22\sqrt G,6/7\}$ & Secs.~\ref{sec:ratio} and \ref{sec:howmuch} \\
$0<G\le 1/12600$ & $I_{\rm fix}/I_*,\,I_{\rm fb}/I_*>99\%$ and $R<10\%$ & Eq.~\eqref{eq:joint} \\
$1/64\le G\le 1/32$ & $1/2<R<3/4$ & Sec.~\ref{sec:howmuch} \\
$G=1/50$ & $I_{\rm fb}/I_*<96.4\%$ and $I_{\rm proj}/I_*>99.9\%$ & Secs.~\ref{sec:howmuch} and \ref{sec:receivers} \\ \hline
\end{tabular}
\end{center}

Put $x=\sqrt G$, $(L,U,Q)=(I_{\rm fix},I_{\rm fb},I_*)/G$ and $K_{\rm fb}=K_0+K_{\rm p}$. Proposition~\ref{prop:fixed} and Eqs.~\eqref{eq:fbexact} and \eqref{eq:trinequantum} give
\[
 R=\frac{U-L}{Q-L}=\frac{(K_{\rm fb}-K_{\rm fix})G+O(G^{3/2})}{C_3 x+O(G)}
  =\frac{K_{\rm fb}-K_{\rm fix}}{C_3}x+O(G).
\]
The log bounds give $K_{\rm fb}-K_{\rm fix}\simeq11.44$ and $(K_{\rm fb}-K_{\rm fix})/C_3\simeq10.08$. The pilot supplies $K_{\rm p}/K_{\rm fb}\simeq69.6\%$ of the correction to $JG$ and $K_{\rm p}/(K_{\rm fb}-K_{\rm fix})\simeq67.2\%$ of the gain over fixed optics.

\textit{Endpoints of the gap.} For $0<G\le1/16$ we have
\begin{equation}
 J-0.48G<L<J-G/4,\qquad
 xT(x)\le Q-J<1.2x,\qquad
 T(x)>0.93 .
 \label{eq:endpoints}
\end{equation}
For $L$ use Eq.~\eqref{eq:tritter} at $r=r_*$. Write $\mu=1+r^2$, $b=r/\mu$, $d=\mu b^2$, $a=[(1-2b)(1+b)^2]^{1/3}$. Compare to independent Poisson counts of mean $\mu G/3$ per port and call the mixture likelihood ratio $W$. Under this comparison law the total $N$ is Poisson of mean $\mu G$ and its labels are uniform. The geometric mean of the three word likelihoods gives $W\ge a^N$. For two identical words or two distinct words, the mean product of their single-label likelihoods is $1+2b^2$ or $1-b^2$, respectively. Thus
\[
 \mathbb E[z^N(W-1)^2]=\mathrm e^{\mu G(z-1)}f(zdG),\qquad
 f(s)=(\mathrm e^{2s}+2\mathrm e^{-s})/3-1 .
\]
The mean comparison divergence is $JG$, so this network loses $\mathbb E[W\ln W]$ from $JG$. Equation~\eqref{eq:chord} bounds the loss by $f(dG)/3+\mathrm e^{\mu G(1/a-1)}f(dG/a)/6<0.48G^2$. Indeed $a>0.89,\ d<0.912,\ \mu<11.34$ and for $0\le s<1$ the series give $\mathrm e^s\le(1-s)^{-1}$ and $f(s)\le s^2+s^3/[3(1-s)]$.

\textit{Information repeated by fixed ports.}
Pad the designs in Sec.~\ref{sec:fixed} to unit mass at zero displacement. Write $\beta=-re$ with $e$ a real unit vector in the phase plane. Use $\mu,b,d$ as above at each radius, and a bar for the average with weights $t_i$. Set $B=\overline{d ee^\top}$, $D=\Tr B$, $\Delta=J-\overline{\Ent Y_\beta}$.

First $D\ge0.91-\sqrt{5\Delta}$. Indeed, at one setting put $\delta=J-\Ent Y_\beta$. For $r\ge1$, Sec.~\ref{sec:correction} gives $F''\le-0.2$, so $\delta\ge0.1(t-t_*)^2$, and $d=1/(1+t^2)$ has slope of magnitude below $0.65$. For $r<1$ we have $\delta\ge J(1-r^2)$ and $\delta>0.04$, the latter by the same curvature at $t=r$ for $r\ge0.95$ and by scaling otherwise. Thus $d\ge(1-\delta)/2\ge0.91-\sqrt{5\delta}$. Average the two cases.

Reveal the counts $N_i(s)$ up to signal $s$ with conditional means $st_iY_i$. Given totals, arrival times are uniform independently of the word. For posterior mean $m_s$, put $Z_s=\sum_i b_i e_i[N_i(s)-st_i\mu_i]$. Since $\mathbb E[Z_s\mid\varepsilon]=-2s B\varepsilon$ and $\mathbb E\varepsilon\varepsilon^\top=\id/2$,
\[
 \mathbb E[m_s Z_s^\top]=-sB,\qquad
 \mathbb E Z_s Z_s^\top=sB+2s^2B^2,\qquad
 \mathbb E m_s m_s^\top\succeq sB/(1+2s).
\]
For the last inequality expand the second moment of $m_s+Z_s/(1+2s)$ and use $B^2\preceq B$.

Apply the first derivative formula of Sec.~\ref{sec:conversion} [Eq.~\eqref{eq:posterior}] to rates $t_iY_i$. At each port the posterior mean intensity per unit weight is $\mu_i(1-2b_i e_i^\top m_s)$. Averaging Eq.~\eqref{eq:ent} with comparison mean $\mu_i$ gives the mean rate $\overline{\Ent Y_\beta}-\mathbb E\overline{\mu h(2b e^\top m_s)}$.

Since $h(v)\ge0.38v^2$ on $[-1,1]$ by $h(v)/v^2=\int_0^1(1-t)/(1-tv)\,\dd t$, the subtracted rate is at least $1.52s\Tr(B^2)/(1+2s)$. Thus
\[
 J-I/G\ge\Delta+\frac{0.38G D^2}{1+2G}
 \ge\frac{0.38G(0.91)^2}{1+2G+5(0.38)G}>\frac G4.
\]
Here $\Tr(B^2)\ge D^2/2$ and the middle step uses Cauchy--Schwarz on $D+\sqrt{5\Delta}$. The bound is uniform and passes to the allowed limits.

\textit{The unrestricted endpoints.} Equation~\eqref{eq:probeall} bounds $Q$ from below. For the upper bound use $p_j(G)\le(1-G+0.52G^2)G^j/j!\le(1-0.96G)G^j/j!$, since the relative sum before the exponential is at most $(1-G^3/6)^{-1}$ and $1-G+G^2/2\le(1-G+0.52G^2)(1-G^3/6)$. In Eq.~\eqref{eq:qopt} the left endpoint may be raised to $0.205$ for $x\le0.08$ or $0.24$ for $x\le0.01$. Indeed the corresponding upper bounds on $\theta$ are $0.052,0.01$. The values of $D$ at those endpoints exceed $1.0497,1.0522$, and their derivatives exceed $0.108,0.027$, respectively, by the same series. Thus the proof on the shorter intervals still gives an interior maximizer with $D_0\ge1.045+2\theta(y_0-0.172)$. For $G\le1/50$, using the applicable left endpoint $y_l$, we have
\[
 Q\le(1-0.96G)[J(1+G/2)+\sqrt2(J-y_l)x] .
\]
This gives $Q-J<1.15x$ up to $x=0.01$ and $Q-J<1.2x$ through $G=1/50$. For $x\ge0.08$ in this last assertion use $1.246-0.46Jx-0.96(1.246)x^2<1.2$. Write $A(G)=1.13243+4.894G$. On $0.14\le x\le0.25$, Eq.~\eqref{eq:qpoint} gives
$Q\le(1-0.96G)A(G)<J+1.2x$.
For $f=45x/(24+5x)<1$, Eqs.~\eqref{eq:firstclick} and \eqref{eq:endpoints} give $(1-f)L+fQ<J+2G<U$. Thus $R>f>7x/4$.

\textit{Weak-light thresholds.}
We have $U\le Q$ by the stopped measurement at $s=G$ and finite grouping. For $0<f\le1$, $R<f$ follows from $U<(1-f)L+fQ$. Up to $x=0.1$, Eq.~\eqref{eq:scorebound} with $h=100G$ gives $U\le J+GV_{\rm w}(x)$, $V_{\rm w}(x)=2000c_0x^2/3+W_{100G}(x)$. By Eq.~\eqref{eq:endpoints} check $f[T(x)+0.48x]-x[V_{\rm w}(x)+0.48]>0$ for $f=11.22x$, $1/4$, $1/2$, $2/3$ up to $x=0.1$, $0.02285$, $0.05$, $0.075$, respectively. In $W_h$ round $1/\sqrt8$, $\sqrt2/5$, $1/\sqrt{24}$ and $2d_0/(5\sqrt6)$ up to $0.35356$, $0.28285$, $0.20413$ and $0.00856$. For the first check divide by $x$ and split at $0.01$. The substitution after Eq.~\eqref{eq:probeall} gives positive coefficients here and for the quartic comparisons in Eq.~\eqref{eq:endpoints}. Thus $R<11.22x$ (automatic for $11.22x>1$). For $x\le0.01$, $1-L/Q<(1.15+0.48x)x/J<1.1x$. Hence for $0<\epsilon\le0.1$,
\begin{equation}
 0<G\le\epsilon^2/126\quad\Longrightarrow\quad
 L/Q,\ U/Q>1-\epsilon/10,\qquad R<\epsilon .
 \label{eq:joint}
\end{equation}
\subsection{A factor of two in signal energy}\label{sec:howmuch}

We show
\begin{equation}
 \frac12<R(G)<\frac34\qquad (1/64\le G\le1/32).
 \label{eq:recoverpoint}
\end{equation}
For the lower bound combine Eqs.~\eqref{eq:qpoint}, \eqref{eq:pilotlower} and \eqref{eq:endpoints}, using $1-G+0.52G^2\le1-0.98G$. Indeed,
\[
 2P(G)>G\big[J_+-G/4+(1-0.98G)A(G)\big].
\]
At both endpoints the difference is positive and its second derivative negative. Apply concavity as before.

\textit{The price of building the bias.}
With $p_j(s)\le(1-s+0.52s^2)s^j/j!$, the proof of Eq.~\eqref{eq:postroot} bounds the expected bias by $(1-s+0.52s^2)[\sqrt{s}+(s+s^{3/2})/\sqrt2]$. Integrating Eq.~\eqref{eq:line} gives $U\le V(x)$ for $x\le1/4$, where
\[
 V(x)=1.0655+0.9848(2x/3+0.35356x^2-0.117x^3-0.235x^4).
\]
Terms of degrees five to seven in the integrated bias divided by $G$ sum to a nonpositive quantity.

Now pad with uninformative counts and split the tap straddling $s_0=(0.07)^2$. Summing counts or taking the normalized sum of quadrature readings preserves the original observation. After rescaling, the initial record has the conditional laws and path budget used in Eq.~\eqref{eq:scorebound} at energy $s_0$, since the squared signal coefficients sum to at most one. With $h=0.49$ this gives at most $s_0(J+9.75s_0)$, more than $\delta_0=6.3\times10^{-5}$ below the integral just used through $s_0$ before rounding. Thus
\begin{equation}
 U\le V(x)-\delta_0/x^2\qquad (0.07\le x\le1/4).
 \label{eq:spend}
\end{equation}
Finite grouping transfers this bound to the allowed limits.

\textit{Upper bounds on the recovered fraction.}
For $0.07\le x\le1/\sqrt{32}$ take $y=0.174$ in Eq.~\eqref{eq:qform} with the probe~\eqref{eq:probe}, $\chi=0$, $\beta=-(1+x/\sqrt2)(1+y/s(y))$. The series in Sec.~\ref{sec:readout} give $D(y)>1.04552$ and $1+y/s(y)<5.01$, so $|\beta|x<1$. Consequently
\[
 Q\ge Q_0(x)=(1-G+0.48G^2)[1.04552(1+G/2)+1.41421(0.87152)x].
\]
Set $L_0=J_--0.48G$, $Q_1=J_-+xT(x)$ from Eq.~\eqref{eq:probeall} and $W=V(x)-\delta_0/x^2$. By Eq.~\eqref{eq:spend} it suffices to prove positivity of the following differences on the indicated intervals.
\[
 \begin{array}{ll}
 (3Q_0+L_0)/4-W & (0.07\le x\le1/\sqrt{32}),\\
 (6Q_1+L_0)/7-W,\qquad Q_1-0.15x-W & (1/\sqrt{32}\le x\le1/4).
 \end{array}
\]
The first difference is positive at $b=0.17678>1/\sqrt{32}$ and the other two at $b=1/4$. In each derivative use $x^j\le b^{j-2}x^2$ for positive terms of degree $j\ge3$. The derivative of the first difference is at most $0.268-1.72x-2x^2-2\delta_0/x^3<0$, using the tangent $2\delta_0/x^3\ge0.2916-1.83x$ at $0.12$. Both remaining derivatives are at most $0.329-1.73x-2x^2<0$. The $2/3$ bound of Sec.~\ref{sec:ratio} covers $x<0.07$. Thus $R<3/4$ through $G=1/32$, where $Q-L>0.93x$ also gives $Q-U>0.15x$. With the upper bound from Theorem~1 in one mode, we obtain
\begin{equation}
R<6/7,\qquad \tfrac3{20}G^{3/2}<I_*-I_{\rm fb}\le12G^{3/2}\qquad(0<G\le1/16).
 \label{eq:certified}
\end{equation}
At $G=0.02$ the same bounds give
\[
 1.0427<L<1.0474,\qquad 1.1306<U<1.1618,\qquad 1.2059<Q<1.2060 .
\]
Use Eqs.~\eqref{eq:endpoints}, \eqref{eq:pilotlower}, \eqref{eq:spend}, $Q_0$ and Eq.~\eqref{eq:qpoint} with $1-G+0.52G^2$.

\section{Two receivers at the same energy and a test of the gain}\label{sec:orthogonal}

\subsection{Two explicit receivers}\label{sec:receivers}

\begin{proposition}[three levels of information]\label{prop:orthogonal}
For the same three equiprobable phases at $G=0.02$,
\begin{equation}
 1.01 I_{\rm fix}<I_2\le I_{\rm fb},\qquad
 1.03 I_{\rm fb}<I_{\rm proj}\le I_* .
 \label{eq:hierarchy}
\end{equation}
Here $I_2$ and $I_{\rm proj}$ refer to the two counting steps and the four-outcome projection below. The latter also exceeds $1.14 I_{\rm fix}$ at this energy and $1.01 I_{\rm fb}$ throughout $0.01\le G\le1/16$.
\end{proposition}

\begin{proof}
\pdfbookmark[3]{Two taps and nine records}{proofbins}\textit{A receiver with nine possible records.}
Split the pulse equally. On each half use a mixer of signal power transmission $1-G/16$ and count one output of signal energy $g=G(1-G/16)/2$. Discard the other. A reference $-\sqrt{g/(G/16)}\,r_*w^a$ supplies displacement $-\sqrt g\,r_*w^a$. The two taps exhaust $G$ on every path.

Bin each count as $0,1,\ge2$, labeled $0,1,2$. Use $a=0$ first, then $a={\bf1}_{j>0}$ given first bin $j$. For word $w^k$ put $\lambda_{ka}=g|w^k-r_*w^a|^2$ and $L(\lambda)=(\mathrm e^{-\lambda},\lambda\mathrm e^{-\lambda},1-(1+\lambda)\mathrm e^{-\lambda})$. The remaining half stays coherent, so
\begin{equation}
 P_{jl}(k)=L_j(\lambda_{k0})L_l(\lambda_{k,{\bf1}_{j>0}}),\qquad
 I_2/G=\frac1G\sum_{j,l=0}^2\Ent P_{jl} .
 \label{eq:nine}
\end{equation}
The nine terms give $I_2/G>1.06699>1.01(19/18)$. For reproduction invert the bracket of Sec.~\ref{sec:correction}. Each mean increases with $r_*$ and lies in $(0,1)$, where $L_0$ decreases and $L_1,L_2$ increase. Bound $\mathrm e^{-\lambda}$ at the endpoints by alternating sums through degrees 11 and 12, reversing bounds in the subtraction for $L_2$. Multiply to enclose $P=P_{jl}(k)$ in $[P^-,P^+]$. Bound $\ln(P^-/\langle P^+\rangle)$ below by $\ell$ using the same log series. Sum $\min(P^-\ell,P^+\ell)\le P\ln(P/\langle P\rangle)$ over $j,k,l$ and divide by $3G$.

\pdfbookmark[3]{The four-outcome projection}{proofprojector}\textit{A fixed projection.}
Set $\beta=-1/\sqrt G$ and $\chi=0$ in Eq.~\eqref{eq:probe}. The three orthonormal vectors
\begin{equation}
 \ket{f_j}=\frac{-\ket0+w^j\ket1+w^{2j}\ket2}{\sqrt3},\qquad j=0,1,2
 \label{eq:trinebasis}
\end{equation}
leave a fourth outcome for three or more photons. The other three have total probability $D(G)=\mathrm e^{-G}T(G)$ with $T(G)=1+G+G^2/2$. Conditional on a conclusive outcome for word $w^k$, Eq.~\eqref{eq:probe} gives probabilities $(1-b)/3$ for $j=k$ and $(1+b/2)/3$ otherwise, with $b=[2\sqrt G(1-G/\sqrt2)+\sqrt2 G]/T(G)$. Since this conditional channel has uniform output,
\begin{equation}
 I_{\rm proj}=D(G)H(b),\qquad H(b)=\frac{(1-b)\ln(1-b)+(2+b)\ln(1+b/2)}3 .
 \label{eq:trinechannel}
\end{equation}

Write $H_j$ for the sum through degree $j$ in the positive series
\[
 H(b)=\sum_{n=2}^\infty\frac{1+2(-1/2)^n}{3n(n-1)}b^n .
\]

Since $D'(h)=-\mathrm e^{-h}h^2/2$, we have $D(G)\geq1-G^3/6$. At $G=1/50$, set $b_0=b(G)=(1100\sqrt2-20)/5101$. Then
\[
 I_{\rm proj}/G>(1-G^3/6)H_9(b_0)/G>1.2050
\]
using $\sqrt2>1.4142135$ in $b_0$. This exceeds $1.14(19/18)$ and $1.03(1.16882)$, so Eqs.~\eqref{eq:trinecoeff} and \eqref{eq:threefb} give both comparisons.

\textit{An interval for the same projector.} Put $x=\sqrt G\in[0.1,0.25]$, $\ell=1.046+0.07x$. We have $b(G)\geq2x\ell$ since the polynomial
$1+0.707(x-x^2)-\ell(1+x^2+x^4/2)$
is concave and positive at both endpoints. Bound $D$ below by $1-1/24576$. The second per-photon bound of Eq.~\eqref{eq:threefb} is at most $\bar U=16/15+2x/3+0.354x^2+0.283x^3$. Expanding and rounding the coefficients down gives
\[
 (1-1/24576)H_5(2x\ell)/x^2-1.01 \bar U
 \ \geq\ 0.0167-0.146x+0.322x^2+x^3/2>0 .
\]
All omitted higher coefficients are positive and the tangent to the cubic at $0.16$ is positive on the interval. This projector has $I_{\rm proj}/G\to1$ as $G\downarrow0$, by Eq.~\eqref{eq:trinechannel}. Reaching the larger limit $J$ in Proposition~\ref{prop:phases} uses a vacuum amplitude that scales with $\sqrt G$.
\end{proof}

\subsection{Loss and phase errors}\label{sec:loss}

Let $G=0.02$ at the receiver entrance. Only the input to the projection undergoes extra attenuation of power transmission $\eta\leq1$ and phase shift $\delta$. Their joint law is independent of the word. With $h=\eta G$ and $z=w^{k-j}\mathrm e^{\mathrm i\delta}$ in the outcome amplitude at $h$, the conditional match probability becomes $[1-b(h,\delta)]/3$, with
\[
 b(h,\delta)=\frac{2\sqrt h(1-h/\sqrt2)\cos\delta+\sqrt2\,h\cos(2\delta)}{T(h)}.
\]
Average the probabilities before computing information. The conclusive channel is cyclic and its output uniform, with mean contrast $\bar b=\langle D(h)b(h,\delta)\rangle/\langle D(h)\rangle$. At fixed match probability, equal off-diagonal entries maximize the entropy of each row. Hence $I\geq\langle D(h)\rangle H(\bar b)$ even for asymmetric phase errors. Both cosine coefficients increase up to $G$ because $hT'(h)/T(h)\leq G(1+G)<1/2-h/(\sqrt2-h)$. Since $D(h)\geq D(G)$ and $H$ increases for positive contrast, we obtain
\[
 \begin{array}{c|cc}
  \text{bounds holding with probability one} &\bar b\text{ exceeds}& I/G\text{ exceeds}\\ \hline
  \eta\geq0.98,\quad|\delta|\leq4^\circ&0.297&1.171\\
  \eta\geq0.998,\quad|\delta|\leq2^\circ&0.3005&1.200
 \end{array}
\]
The entries follow from $\cos u\geq1-u^2/2$ in radians, $\pi<22/7$ and $(1-G^3/6)H_6(\bar b)/G$. The denominator uses the original signal energy. Both rows beat ideal feedback. They give no allowance for imperfections inside the projection or for sampling fluctuations.

\subsection{Testing a gain above one percent}\label{sec:test}

Destructive interference suppresses matches in Eq.~\eqref{eq:trinebasis}. To test for a gain above $1\%$ over feedback at the true energy, we reject for few matches and penalize every inconclusive report, even if its probability depends on the input.

\begin{proposition}[unknown fixed energy]\label{prop:trineenergy}
Use $N=3.2\times10^7$ independent trials of one channel with independent uniform labels $k$. The receiver learns $k$ only through $\ket{\sqrt G\,w^k}$. Fix the output labels, sample size and one design below before sampling. Assume the common energy $G$ lies in the independently calibrated interval $[G_-,G_+]$, $G_\pm=0.02\pm\epsilon$. Record $Y\in\{0,1,2,\perp\}$, assigning \emph{every} inconclusive result to $\perp$. With $M$ matches $Y=k$ and $E$ inconclusive results, reject $I(k;Y)\le1.01 I_{\rm fb}(G)$ when $7M+2E\le7Nx$.
\[
\begin{array}{l@{\qquad}c@{\qquad}c@{\qquad}c}
 \text{Design}& \text{Tolerance }\epsilon & \text{Score cutoff }x & \text{Integer cutoff }7Nx\\ \hline
 \text{Primary}&10^{-4}&0.23350&52\,304\,000\\
 \text{Tighter calibration}&10^{-5}&0.23374&52\,357\,760
\end{array}
\]
For either design, false rejection under the null and a miss for the ideal projection each have probability below $3\%$. The tighter design retains the miss bound if each conclusive label is independently replaced by a uniform label with fixed probability $\rho\le0.005$. Account separately for calibration failures.
\end{proposition}

\begin{proof}
Score $Z=1$ for a match, $2/7$ for $\perp$ and zero otherwise, giving sample mean $(7M+2E)/(7N)$. Put $\Delta=2\times10^{-4}$, $u=x+\Delta$ and $v=x-\Delta$. For both designs the population mean $z=\langle Z\rangle$ satisfies $z>u$ under the null and $z\le v$ under the stated alternatives.

\textit{Information from the score.}
For each conclusive $j$ of positive probability, compare the posterior with the distribution assigning $u$ to $k=j$ and $(1-u)/2$ to each other input. By nonnegative divergence, averaging $\ln a$ on matches, $\ln c$ on other conclusive outcomes and zero on $\perp$ bounds $I$ below, where $a=3u$, $c=3(1-u)/2$. Both designs have $a^2c^5<1$, so we may lower zero to $(2\ln a+5\ln c)/7$. Thus $z\le u$ implies
\[
 I\ge z\ln a+(1-z)\ln c\ge H(1-3u)>H_6(1-3u)>1.01 I_{\rm fb}(G).
\]
Indeed the second bound in Eq.~\eqref{eq:threefb} increases with $G$. Rounding $\sqrt{G_+}$ and $1/\sqrt2$ up to six decimal places in $B$ gives $1.01\,G_+[16/15+B(G_+)]<H_6(1-3u)$ for both designs.

\textit{Expected score under the alternatives.}
Replacement multiplies $b(G)$ by $1-\rho$. Thus $z=D(G)[1-(1-\rho)b(G)]/3+2[1-D(G)]/7$. This increases with $\rho$. The ideal match probability $\mathrm e^{-G}(1-\sqrt G-G/\sqrt2)^2/3$ decreases on both intervals. Taking $\rho=0$ and $0.005$ in the first and second rows, respectively, gives
\[
 z\le(1-\rho)(1-G_-+G_-^2/2)(1-\sqrt{G_-}-G_-/\sqrt2)^2/3+\rho/3+G_+^3/6<v .
\]

\textit{The two error probabilities.}
Take $q=u$ for the lower tail under the null and $q=v$ for the upper tail under the alternative. With $t=\ln[x(1-q)/(q(1-x))]$, convexity on $[0,1]$ and the bound on $z$ give $\langle\mathrm e^{tZ}\rangle\le1-q+q\mathrm e^t$. On the relevant tail $\exp(t\sum Z)\ge\exp(tNx)$. Independence bounds either probability by $\exp[-Nd_2(x\Vert q)]$, with $d_2=x\ln(x/q)+(1-x)\ln[(1-x)/(1-q)]$. The divergence has value and slope zero at $x=q$ and curvature $1/[x(1-x)]\ge1/0.18$ on $[0.233,0.2344]$. Hence both probabilities are at most
\[
 \exp[-N\Delta^2/0.36]=\mathrm e^{-32/9}<0.03 .
\]
For the strict inequality, the exponential series for $\mathrm e^{32/9}$ through degree eight already exceeds $100/3$.
\end{proof}

\textit{Information and test power.}
For $G=0.0199$, $\rho=0.005$ we get $(1-\rho)b(G)>0.29877$ and $z>0.23374$. Although $H_6$ gives $I>1.02 I_{\rm fb}$, the primary test certifies the gain with probability below $0.6\%$ by the same lower-tail argument at $q=0.23374$. Increasing $N$ at fixed fractional cutoff drives this probability to zero.

\pdfbookmark[3]{Independent failures}{prooferasures}\textit{An independent failure budget.}
In a separate model the ideal projection operates with probability $s$ and otherwise reports $\perp$, independently of word, outcome and other trials. The ideal inconclusive probability is word independent, so the ideal information $I_0$ and score $z_0$ change to $I_s=sI_0$ and $z_s=sz_0+(1-s)2/7$.
At $G=0.02$ the match formula gives $z_0<0.232985$ using the exponential through degree four and $1-D\le G^3/6$. The endpoint bound gives $z_0<0.233245$ throughout the primary interval.

With the information bounds in the proof of Eq.~\eqref{eq:hierarchy}, these give the following separate conditions for the primary design.
\[
\begin{array}{l@{\qquad}l@{\qquad}c}
 \text{Energy}&\text{Guarantee}&\text{Sufficient condition}\\ \hline
 G=0.02&I_s>1.01 I_{\rm fb}&s\ge0.9797\\
 &z_s<x&s\ge0.9903\\
 &z_s\le v\ \text{(miss probability below }3\%\text{)}&s\ge0.9941\\
 \text{Primary interval}&z_s\le v\ \text{(same miss bound)}&s\ge0.999
\end{array}
\]

\section{Equal overlap magnitudes and different information gaps}\label{sec:finite}

For uniform $k=0,1,2$ compare $A_k=\sqrt G(w^k,0)$ and $B_k=\sqrt{G/2}(w^k,w^{2k})$. Appending vacuum to $A$ changes no optimum. Optics already allows vacuum, and compressing each effect to that vacuum gives a one-mode measurement. Both photon totals are Poisson of mean $G$. For $j\ne k$ the overlaps $\exp(Gw^{k-j}-G)$ and $\exp(-3G/2)$ agree in modulus. In $A$ the factor $w^{2k}$ first appears at two photons. In $B$ both phase factors occur at one photon.

\textit{The two-mode comparison.}
Supply the missing Fourier component of $B$ locally with amplitude $4\sqrt{G/2}$. An inverse Fourier transform gives count means $4g$ at port $k$ and $g$ at each other port, with $g=3G/2$. Exactly one count occurs with probability $6g\mathrm e^{-6g}$ for every input. Given this event and word $k$, the count is at $k$ with probability $2/3$ and at each other port with probability $1/6$. The marginal is uniform, so the label gives $(\ln2)/3$ nats. For small $g$ the quantum optimum is $Q=2(1-\mathrm e^{-g})\ln2$ by Eq.~\eqref{eq:pyramid} below. Retaining the label on one-count records gives
\[
 0\le Q-I_{\rm fb}^B\le Q-I_{\rm fix}^B\le Q-I_4
 \le 2\ln2\,(1-\mathrm e^{-g}-g\mathrm e^{-6g})=O(G^2),
\]
where $I_4$ uses all counts at reference ratio $\gamma=4$. Thus the $G^{3/2}$ loss survives feedback for $A$ and disappears with fixed optics for $B$.

\textit{Retuning the reference.}
For $m\ge2$, take $d=m+1$ equally likely words with amplitudes $\sqrt n\exp(2\pi\mathrm i kl/d)$, $n=G/m$, $0\le k\le m$, $1\le l\le m$. Supply mode $l=0$ locally with amplitude $\gamma\sqrt n$, $\gamma\ge1$ real. Inverse Fourier transformation gives amplitude $\sqrt{n/d}(\gamma-1+d\delta_{jk})$ at port $j$. With $g=dn$, $u=(\gamma-1)/d$, the independent counts have means $g(1+u)^2$ at $k$ and $gu^2$ elsewhere. Any orthogonal rows of unimodular entries with first column one work with conjugate rows at the receiver. At $\gamma=1$ this sorts the words and recovers Guha's receiver for real Hadamard rows of order a power of two~\cite{guha2011structured}.

\begin{proposition}[common reference]\label{prop:retune}
Let $Q$ denote the quantum optimum, $I(g,u)=I_\gamma$ the interferometer information, $I_{\rm opt}=\sup_{u\ge0}I(g,u)$ and $u_0=1/(m-1)$. For fixed $m$ as $g\downarrow0$,

\[
 \frac{Q}{I_{\rm opt}}-1=c g+O(g^2),\qquad
 I_{\rm opt}-I(g,u_0)=b g^3+O(g^4),\qquad c,b>0 .
\]

The quantum advantage over this family is of second order in block energy. The fixed ratio $\gamma_0=2m/(m-1)$ is optimal within the family through that order.
\end{proposition}

\begin{proof}
\textit{Quantum optimum.} Distinct words $\psi_k$ have overlap $s=\mathrm e^{-g}$ since their amplitudes have inner product $-n$. For $1-s\le(m-1)^2/(md)$, the optimum identified in Refs.~\cite{kaszlikowski2004criteria,englert2010well} and proved by Holevo and Utkin~\cite{holevo2025accessible} is
\begin{equation}
 Q=\frac{m}{d}\,\rho_m(1-\mathrm e^{-g}),\qquad \rho_m=\frac{d}{m-1}\ln m .
 \label{eq:pyramid}
\end{equation}

To see this directly, refine as in Sec.~\ref{sec:signals} and write $X_i(k)=\langle f_i|\psi_k\rangle$. The uniform logarithmic Sobolev inequality~\cite{diaconis1996logarithmic} (Theorem~A.1) gives $\Ent|X_i|^2\le\rho_m\Var|X_i|\le\rho_m\Var X_i$ by the triangle inequality, with $\Var X=\langle|X|^2\rangle-|\langle X\rangle|^2$. Thus $\sum_i\Var X_i=1-\|d^{-1}\sum_k\psi_k\|^2=m(1-s)/d$. For equality take $t=\sqrt{1-s}/(m-1)$ and rows $X_j(k)=t[1+(m-1)\delta_{jk}]$ plus a constant row $\sqrt{(1+ms-4m^2t^2)/d}$, real by the branch condition. The first $d$ rows form a matrix with eigenvalues $2mt$ on constants and $(m-1)t$ on their complement. Thus the column Gram matrix has eigenvalues $1+ms,1-s$ on those subspaces, exactly as for the words. This defines an isometry on their span. Reading the row yields zero information from the constant row and $m(m-1)t^2\ln(m)/d$ per other row.

\textit{Optimizing the optical measurement.} The total count is Poisson of mean $gA$ with $A=(1+u)^2+mu^2$. Given word and total, the randomly ordered labels are independent as in Eq.~\eqref{eq:whole}. Each copies the word with probability $a=(1+2u)/A$ and otherwise draws uniformly. Its information is $J_m(a)$, where
\[
 J_m(x)=\frac{(1+mx)\ln(1+mx)+m(1-x)\ln(1-x)}d .
\]
The channel is symmetric and squaring it replaces $a$ by $a^2$. Hence two labels share $J_m(a^2)$ nats and together give $2J_m(a)-J_m(a^2)$. Keeping only one-count records for the lower bound and using entropy subadditivity for the upper gives $\mathrm e^{-gA}F(u)\le I(g,u)/g\le F(u)$ with $F=AJ_m(a)$.

For $u>0$ set $x=1+1/u$. Then $F'(u)=2uW(x)$, where
\[
 W(x)=2x\ln x+(x+m)\ln\frac d{x^2+m},\qquad
 W''(x)=\frac{2m(x-1)(x^2-m)}{x(x^2+m)^2}.
\]
Since $W(1)=W'(1)=W(m)=0$, $W$ is negative between $1$ and $m$, then positive, with $W'(m)>0$. Thus $F$ rises to $u_0$ and falls thereafter, with $F''(u_0)<0$. Outside any fixed neighborhood of $u_0$ the upper bound is strictly below the lower bound at $u_0$ for sufficiently small $g>0$, even for arbitrarily bright references.

At $u_0$ the correct and individual wrong label probabilities are $m/d$ and $1/(md)$. Since $A(u_0)=md/(m-1)^2$, $F(u_0)=m\rho_m/d$. Near $u_0$ the first two counts give
\[
 I(g,u)/g=F(u)-g C(u)/2+O(g^2),\qquad C=A^2J_m(a^2),
\]
also through two $u$ derivatives. The argument after Eq.~\eqref{eq:whole} applies because all label probabilities are smooth and bounded away from zero here, so differentiating costs only polynomial factors in the count. Hence local strict concavity gives a unique maximum for small positive $g$. Its stationary equation gives $u_*=u_0+\tau g+O(g^2)$ with $\tau=C'(u_0)/[2F''(u_0)]$. Taylor expansion about $u_0$ gives $b=-F''(u_0)\tau^2/2$. Since $Q=F(u_0)(1-e^{-g})$ near zero by Eq.~\eqref{eq:pyramid}, $2c=C(u_0)/F(u_0)-1$.

To see the signs, put $a_0=a(u_0)=(m-1)/m$ and $N(x)=2J_m(x)-xJ_m'(x)$. Here $N(0)=N'(0)=N(a_0)=0$ and $N''(x)=mx(m-1-2mx)/[(1+mx)^2(1-x)^2]$ changes sign once from positive to negative on $(0,a_0)$. Thus $N>0$ on $(0,a_0)$, and $J_m(x)/x^2$ decreases there. Hence $C(u_0)/F(u_0)>A(u_0)a_0^2=d/m>1$. Also $C'(u_0)=4A(u_0)N(a_0^2)/a_0>0$, so $\tau<0$ and $b>0$.

\end{proof}

For $B$, $m=2$ and $u_0=1$ give $F(1)=2\ln2$, $C(1)=18\ln(9/8)$ and $Q-I_4=\tfrac98[18\ln(9/8)-2\ln2]G^2+O(G^3)$. The coefficient is positive since $(9/8)^9>2$. It applies to $\gamma_0=4$. For both optimized optical classes we obtain only the $O(G^2)$ upper bound on the loss.

\hypersetup{bookmarksnumbered=false}
\bibliography{Reference}